\documentclass[12pt]{article}
\usepackage[margin=1in]{geometry}
\usepackage{setspace}
\usepackage{amsmath, amsfonts}
\usepackage{graphicx}
\usepackage{amssymb}
\usepackage{latexsym}
\usepackage{amsfonts, theorem}  
\usepackage{url}
\usepackage{natbib}
\usepackage{xr} 
\usepackage{chngcntr}
\usepackage{float}

\makeatletter
\newcommand*{\addFileDependency}[1]{
  \typeout{(#1)}
  \@addtofilelist{#1}
  \IfFileExists{#1}{}{\typeout{No file #1.}}
}
\makeatother

\newcommand*{\myexternaldocument}[1]{%
    \externaldocument{#1}%
    \addFileDependency{#1.tex}%
    \addFileDependency{#1.aux}%
}

\ifx\dummy\undefined
  \begingroup
    \renewcommand{\bibcite}[2]{}
    \myexternaldocument{WebApp_VAR_IPTW_noncons_v12}
  \endgroup
\fi

\usepackage{enumerate}
\newtheorem{defn}{Definition}[section]

\newtheorem{thm}[defn]{Theorem}

\newtheorem{assu}[defn]{Assumption}

\newcommand{\cip}{\mbox{$\perp\!\!\!\perp$}}
\def\bSig\mathbf{\Sigma}

\title{Marginal Structural Models for cluster-level interventions: improved efficiency with estimated weights}

\author{\small Judith J.~Lok$^{1}$, 
Ashley Buchanan$^{2}$, and
Donna Spiegelman$^{3}$\\
\small $^{1}$Department of Mathematics and Statistics, Boston University, Boston, Massachusetts, U.S.A.\\
\small $^{2}$Department of Pharmacy Practice and Clinical Research, College of Pharmacy,\\
\small University of Rhode Island, Kingston, Rhode Island, U.S.A. \\
\small $^{3}$Center for Methods for Implementation and Prevention Science (CMIPS),\\ 
\small Yale School of Public Health, Yale University, New Haven, Connecticut, U.S.A.}

\begin{document}

\maketitle

\begin{abstract}
Interventions given at the cluster level or to one individual in each cluster are increasingly common in public health research. Clusters can be (health) centers or groups of people who know each other. When the interventions are not randomized, Inverse Probability of Treatment Weighting (IPTW) of Marginal Structural Models (MSMs) is often used to estimate the effect of time-dependent interventions. When interventions are randomized, MSMs can account for noncompliance. MSMs with a fixed working covariance matrix often lead to consistent, asymptotically normal intervention effect estimators. 

Confidence interval/variance estimation is complicated, because the weights underlying MSMs are usually estimated, affecting the variance. Hence many analysts use the bootstrap to obtain confidence intervals, which for large datasets uses considerable computing time. Others have shown that for independent units/participants, Inverse Probability of Censoring Weighting and IPTW ignoring estimation of the weights lead to conservative inference. Therefore, some researchers avoid the bootstrap by using a robust estimator of the variance that does not account for estimation of the weights. We derive an analogous result for cluster-level interventions, delivered to clusters of individuals, and time-dependent treatments. We also provide a correction to the conservative variance, show when it leads to gains, and provide publicly available software. The methods are illustrated with HPTN037, a network-level randomized study evaluating how a repeated peer education intervention affects HIV risk behavior over time in Philadelphia.
\end{abstract}


\section{Introduction}


Cluster-level interventions are increasingly common in public health research, with interventions given at the cluster level or to one individual per cluster but affecting all individuals in the cluster. Clusters can consist of participants in the same hospital, village, or community. In observational studies, where the interventions are not randomized, standard methods to estimate intervention effects may not lead to consistent estimates. Inverse Probability of Treatment Weighting (IPTW) of Marginal Structural Models (MSMs; \citeauthor{MSM1}, \citeyear{MSM1} and \citeauthor{MSM2}, \citeyear{MSM2}) 
is often used to estimate the effect of time-dependent interventions from observational studies. When the initial intervention is randomized, MSMs can account for noncompliance. MSMs can estimate how unconditional mean outcomes depend on fixed time-dependent treatment strategies, or how mean outcomes depend on both the treatment strategies and (a subset of) the baseline covariates. 

This article shows that also in clustered data settings, MSMs combined with a fixed working covariance matrix lead to consistent, asymptotically normal intervention effect estimators, provided that there is no unmeasured confounding at the cluster level and the models are correctly specified. Confidence interval/variance estimation for MSMs is complicated because the weights that underlie MSMs are usually estimated, affecting the variance. This often leads analysts to use the bootstrap to calculate standard errors, which for large datasets uses considerable computing time. In addition, in the presence of near-positivity violations, some bootstrap samples may lead to models not converging, making the bootstrap unreliable.

\cite{RR95} showed that for independent identically distributed (iid) units/participants subject to censoring, Inverse Probability of Censoring Weighting ignoring estimation of the weights and using a sandwich estimator of the variance leads to conservative inference. \cite{R99} Theorem~3.3 showed the same is true for IPTW of MSMs for iid units/participants. \cite{lunceford2004stratification} showed the same for iid units/participants and point treatments. \cite{kostouraki2024variance} provides R code for this setting, also for the treatment effect in the treated, motivated by linearization. \cite{lok2022estimating} showed that this phenomenon also occurs in other settings with iid observations where the parameters of interest do not depend on the nuisance parameters, provided that 1.\ unbiased estimating equations depending on the nuisance parameters are used to estimate the parameters of interest, and 2.\ the nuisance parameters are estimated using maximum (partial) likelihood estimation leading to (partial) score equations. Thus, in these iid settings, some researchers avoid the bootstrap by using a sandwich (or robust) estimator of the variance that does not account for estimation of the weights, leading to conservative inference.

\cite{Hajage} developed variance estimation in settings with iid observations for a propensity score weighted marginal hazard ratio, depending on treated/untreated at baseline, using influence function linearization. \cite{shu2021variance} developed an asymptotically equivalent closed form correction to the sandwich estimator of the variance in the same setting, and proved that without this correction, the sandwich estimator of the variance ignoring estimation of the weights is conservative. They did not find substantial improvements from including this correction in an application to a setting with independent observations, but found substantial improvements in a simulation study and an application to a setting with clustered data. \cite{Austin} carried out simulation studies in the same setting and showed that the sandwich estimator of the variance ignoring estimation of the weights, also described in \cite{Joffe2004model}, can also be conservative in practice. MSMs are different from the models studied in \cite{sullivan1994cautionary}, who condition on time dependent covariates, whereas MSMs either do not condition on covariates or condition on baseline covariates only.

We show that also for cluster-level interventions, delivered to groups or clusters of individuals, time-dependent treatments and an outcome following a generalized linear model, the sandwich estimator of the variance ignoring estimation of the weights leads to conservative inference. This article also provides a correction to this conservative variance, and publicly available software that implements these consistent variance estimators and the resulting Wald-type confidence intervals for clustered data modeled with MSMs and fitted with IPTW. 

The variance derivations here lead to results analogous to \cite{RR95}, but for time-dependent treatments at the cluster level and possible within-cluster correlation, as opposed to time-dependent censoring and independent observations. This article considers the asymptotic variance of the parameter of interest as the number of clusters $K$ tends to infinity, and uses this asymptotic variance to estimate the variance and corresponding Wald-type confidence intervals in finite samples. Furthermore, it shows when one can expect gains from using the consistent estimator of the variance. We also provide explicit formulas for the variance correction term, finite-sample adjustments, and flexible R and SAS code.

A simulation study with cluster-level interventions and within-cluster correlation shows that the consistent variance- and interval estimators work well in finite samples. The methods are illustrated with HPTN 037, a network-level longitudinal randomized study among people who inject drugs in Philadelphia evaluating how a repeated peer education intervention to reduce HIV injection risk behaviors affects HIV risk behavior over time.


\section{Setting and Notation}

This article considers clustered observational longitudinal studies, where observations within a cluster might be more similar than observations from different clusters. $K$ is the number of clusters, $n_k$ the number of participants in cluster $k$, and $J$ the number of time points after baseline. $L_{kij}$ are the covariates of participant $i$ in cluster $k$ at time $j$, for $j=0,1,\ldots,J$. $A_{kj}$ is the cluster-level treatment initiated at time $j$. $Y_{kij}$ is the outcome of participant $i$ in cluster $k$ at time $j$. The observed data are $(L_{ki0},A_{k0},L_{ki1}, Y_{ki1}, A_{k1},\ldots,L_{kiJ},Y_{kiJ})$ for clusters $k=1,\ldots,K$, participants $i=1,\ldots, n_k$ in cluster $k$, and times $j=0,\ldots,J$. Write $\overline{L}_{kij}=\left(L_{ki0},L_{ki1},\ldots,L_{kij}\right)$ and $\overline{Y}_{kij}=\left(Y_{ki0},Y_{ki1},\ldots,Y_{kij}\right)$ for the covariate- and outcome histories of participant $i$ in cluster $k$ up to and including time $j$. Write $\overline{A}_{kj}=\left(A_{k0},A_{k1},\ldots,A_{kj}\right)$. Write $\overline{L}_{kj}=\left(\overline{L}_{k1j},\overline{L}_{k2j},\ldots,\overline{L}_{kn_kj}\right)$ and $\overline{Y}_{kj}=\left(\overline{Y}_{k1j},\overline{Y}_{k2j},\ldots,\overline{Y}_{kn_kj}\right)$ for the covariate and outcome histories of all participants in cluster $k$. The data from the different clusters $k$ are assumed to be independent and identically distributed (iid), with possible dependencies of observations among participants~$i$ in the same cluster~$k$.

Interested lies in how the outcomes depend on the treatments. Let $Y_{kij}^{(\overline{a}_{j-1})}$ and $L_{kij}^{(\overline{a}_{j-1})}$ be the (counterfactual) outcome and covariates of participant $i$ in cluster $k$ at time $j$ if, possibly counter-to-fact, their cluster-level treatment were equal to $\overline{a}_{j-1}$.

\section{Cluster-level Marginal Structural Models (MSMs): Assumptions, Consistency, and Asymptotic Normality}

When specifying MSMs for cluster-level treatments and individual outcomes, one first chooses a subset $X_{ki}$ of the baseline covariates $L_{k0}$ relevant to participant $i$, depending on the research question. If a marginal model is preferred, $X_{ki}$ is empty. For a conditional model, $X_{ki}$ can be any subset of the baseline covariates $L_{k0}$ in cluster $k$, both at the individual and the cluster level. MSMs model how the mean outcomes under treatment $\overline{a}$ depend on $\overline{a}$ and $X_{ki}$:
\begin{assu}\label{MSM} (Marginal Structural Model, MSM). For $j\geq 1$,
\begin{equation*} E\bigl[Y_{kij}^{(\overline{a}_{j-1})}|X_{ki}\bigr]=\mu_{kij}(X_{ki},\overline{a}_{j-1};\beta),
\end{equation*}
where  $\beta^*\in \mathbb{R}^d$ is the true $\beta$. $\mu_{kij}(X_{ki},\overline{a}_{j-1};\beta)$ is twice continuously differentiable in $\beta$, and $X_{ki}$, $A_{kj}$, and $\beta$ take values in compact spaces.
\end{assu}
In many applications, $X_{ki}=L_{ki0}$ or the model of interest does not condition on baseline covariates ($X_{ki}$ is empty).
Twice continuously differentiable can be relaxed to once continously differentiable with a derivative that is Lipschitz in $\beta$ with a Lipschitz constant that does not depend on $(X_{ki},\overline{a}_{j-1})$, or even just a Lipschitz constant with finite second moment. 

MSMs are used when treatments are not (or not all) randomized. To fit MSMs, one typically assumes No Unmeasured Confounding: the probability of treatment may depend on past observed data in the cluster, and not further on the prognoses of participants in the cluster. Formally, where of note, $\overline{L}_{kj}$ can include outcomes at cluster $k$ up to time $j$:

\begin{assu} (No Unmeasured Confounding). \label{nuc} For all fixed $\overline{a}_{J-1}$ consistent with $\overline{a}_{j-1}$,
\begin{equation*}
(\overline{Y}_{kJ}^{(\overline{a}_{J-1})},\overline{L}_{kJ}^{(\overline{a}_{J-1})}) \cip A_{kj} \mid \overline{L}_{kj}, \overline{A}_{kj-1}=\overline{a}_{j-1}.
\end{equation*}

\end{assu}
That is, any cluster’s probability of receiving the treatment may depend on the covariate- and treatment history of everyone in the cluster, but given that, not on their prognoses with respect to the outcome of interest, $(\overline{Y}_{kJ}^{(\overline{a}_{J-1})},\overline{L}_{kJ}^{(\overline{a}_{J-1})})$. 
One typically also assumes Positivity:
\begin{assu} (Positivity). \label{pos} For all $(\overline{l}_{j},\overline{a}_j,j)$,
$P\left(A_{kj}=a_{j}|\overline{L}_{kj}=\overline{l}_{j}, \overline{A}_{kj-1}=\overline{a}_{j-1}\right)>0$.
\end{assu}
Positivity requires that any treatment history has a positive probability of being observed in any type of cluster. A consistency assumption is also needed, often not even mentioned, since it simply states that if the observed treatment is $\overline{A}_{kj-1}=\overline{a}_{j-1}$ until time $j$ in a cluster, one observes covariates and outcomes under treatment $\overline{a}_{j-1}$ until time $j$:
\begin{assu} (Consistency). \label{consistency} On $\overline{A}_{kj-1}=\overline{a}_{j-1}$, for each $j\geq 1$,\\
$(\overline{Y}_{kij},\overline{L}_{kij})=(\overline{Y}^{(a_{j-1})}_{kij},\overline{L}^{(a_{j-1})}_{kij})$.
\end{assu}
Assumption~\ref{consistency} also implies that which version of treatment $\overline{A}_{kj-1}$ is taken does not affect the outcomes of interest, which is relevant for example when the treatment considered is antiretroviral treatment (yes/no) and more than one type of antiretroviral treatment is used in the study. In the application of Section~\ref{Application}, this word of caution does not apply.

A parametric model for the treatment process (the propensity score, see e.g. \citeauthor{prop} \citeyear{prop}) is assumed; in this case, a logistic regression model pooled over the time points $j$, for the probability of treatment given the past:

\begin{assu}\label{prop} (Pooled logistic regression model for treatment probabilities over time).
\begin{equation*}p_\eta\left(A_{kj}=1|\overline{L}_{kj}=\overline{l}_{j}, \overline{A}_{kj-1}=\overline{a}_{j-1}\right)
=p_{kj}(\eta)=\text{expit}\left(\eta g\left(\overline{l}_{j}, \overline{a}_{j-1}\right)\right),
\end{equation*} 
for some known function $g(\overline{l}_{j},\overline{a}_{j-1})$ depending on the covariate- and treatment history in the cluster, where expit$(x)=e^{x}/(1+e^x)$. $\eta^*\in\mathbb{R}^p$ is the true $\eta$.
\end{assu}

When using stabilized weights to improve precision (\citeauthor{MSM1} \citeyear{MSM1}, \citeauthor{MSM2} \citeyear{MSM2}, 
one additionally specifies a model for how the treatment probabilities depend on the baseline covariates $X_k$ \emph{included in the MSM}:
\begin{assu} \label{propnum} (Model for the dependence of treatment probabilities on baseline covariates $X_k$ included in the MSM).
\begin{equation*}p_{\xi}\left(A_{kj}=1|X_{k}=x, \overline{A}_{kj-1}=\overline{a}_{j-1}\right)=\tilde{g}\left(x,\overline{a}_{j-1};\xi\right),
\end{equation*} 
with $\tilde{g}$ depending on $x$, past cluster-level treatments $\overline{a}_{j-1}$, and a parameter $\xi$ (in a continuously differentiable way). This model $p_\xi$ does not need to be correctly specified. Write $\xi^*\in\mathbb{R}^q$ for the ``true'' $\xi$, which could either parameterize the true underlying probabilities (if the model is correctly specified) or be the limiting value of $\hat{\xi}$ as $K\rightarrow\infty$. 
\end{assu}

\section{Marginal Structural Models (MSMs): Estimation}\label{EEsection}

If treatment at each time $j$ were randomized, one could estimate the parameter $\beta^*$ of the MSM of Assumption~\ref{MSM} by solving the unbiased estimating equations
\begin{equation*}
\sum_{k=1}^K\sum_{i=1}^{n_k}\sum_{j=1}^J
\left(\frac{\partial}{\partial \beta} \mu_{kij}(X_{ki},\overline{A}_{kj-1};\beta)\right)^\top (Y_{kij}-\mu_{kij}(X_{ki},\overline{A}_{kj-1};\beta))=0,
\end{equation*}
or equivalently
\begin{equation}\label{EErnd}
\sum_{k=1}^K\sum_{i=1}^{n_k}\sum_{j=1}^J\sum_{\overline{a}_{j-1}} 1_{\overline{A}_{kj-1}=\overline{a}_{j-1}}
\left(\frac{\partial}{\partial \beta} \mu_{kij}(X_{ki},\overline{a}_{j-1};\beta)\right)^\top (Y_{kij}-\mu_{kij}(X_{ki},\overline{a}_{j-1};\beta))=0.
\end{equation}
This includes both settings where there is no dependence between the different participants within a cluster $k$ and Generalized Linear Models 
with a working identity variance matrix. 

The estimating equations can be adapted to independent working variance structures depending on $X_{ki}$ and $\overline{A}_{kj-1}$, as often done for Generalized Estimating Equations (GEEs), without changing any of the theory below: if the variance of the $Y_{kij}\bigl(\overline{a}_{j-1}\bigr)$ is a known function $V\bigl(X_{ki},\overline{a}_{j-1};\beta\bigr)$ of $\beta$, the following estimating equations are commonly used:
\begin{eqnarray}\label{EErndalt}
\lefteqn{U_1\left(\beta\right)=\sum_{k=1}^K\sum_{i=1}^{n_k}\sum_{j=1}^J\sum_{\overline{a}_{j-1}} 1_{\overline{A}_{kj-1}=\overline{a}_{j-1}}
\Bigl(\frac{\partial}{\partial \beta} \mu_{kij}(X_{ki},\overline{a}_{j-1};\beta)\Bigr)^\top}\cdot\;\;\;\;\;\;\;\;\nonumber\\
&&\;\;\;\;\;\;\;\;\cdot V^{-1}\bigl(X_{ki},\overline{a}_{j-1};\beta\bigr)(Y_{kij}-\mu_{kij}(X_{ki},\overline{a}_{j-1};\beta))=0.
\end{eqnarray}
A diagonal working correlation matrix is also advocated in \cite{tchetgen2012specifying}, who show that consistency can be compromised when combining IPTW with a more complicated estimated correlation matrix.

For binary outcomes,
$V\bigl(X_{ki},\overline{a}_{j-1};\beta\bigr)=\mu_{kij}(X_{ki},\overline{a}_{j-1};\beta)(1-\mu_{kij}(X_{ki},\overline{a}_{j-1};\beta))$.
One often posits a (canonical) logistic regression model $\mu(X_{ki},\overline{a}_{j-1};\beta)$ for the mean, say with predictors $\vec{g}(X_{ki},\overline{a}_{j-1})$, such as $\vec{g}(X_{ki},\overline{a}_{j-1})=(1,X^\top_{ki},\sum_{m=0}^{j-1} a_{m})^\top$. Then
\begin{equation*}\mu_{kij}(X_{ki},\overline{a}_{j-1};\beta)=\text{expit}\Bigl(\beta_0+\beta_1 X_{ki}+\beta_2 \sum_{m=0}^{j-1} a_{m}\Bigr),
\end{equation*}
\begin{equation*}\frac{\partial}{\partial \beta}\mu_{kij}(X_{ki},\overline{a}_{j-1};\beta)
=\bigl(\begin{array}{ccc} 1 & X_{ki} & \sum_{m=0}^{j-1} a_{m}\end{array}\bigr)\,\mu(X_{ki},\overline{a}_{j-1};\beta) \bigl(1-\mu(X_{ki},\overline{a}_{j-1};\beta)\bigr),
\end{equation*}
so that the estimating equations~(\ref{EErndalt}) reduce to 
\begin{equation}\label{EEcan}
\sum_{k=1}^K\sum_{i=1}^{n_k}\sum_{j=1}^J\sum_{\overline{a}_{j-1}} 1_{\overline{A}_{kj-1}=\overline{a}_{j-1}}
\vec{g}(X_{ki},\overline{a}_{j-1})(Y_{kij}-\mu_{kij}(X_{ki},\overline{a}_{j-1};\beta))=0.
\end{equation}
For Poisson regression with the (canonical) log link,
$V\bigl(X_{ki},\overline{a}_{j-1};\beta\bigr)=\mu_{kij}(X_{ki},\overline{a}_{j-1};\beta)$,
and the estimating equations~(\ref{EErndalt}) also reduce to the estimating equations~(\ref{EEcan}).

The derivations in this article use the most commonly used estimating equations~(\ref{EErndalt}). In general, one can use any function of $(X_{ki},\overline{a}_{j-1},\beta)$ instead of $V^{-1}$; if those estimating equations are preferred, or the estimating equations~(\ref{EErnd}) or~(\ref{EEcan}), $U_1$ can easily be adapted.

IPTW of MSMs weights these estimating equations so that in the IPTW-weighted population, treatment can be considered randomized: IPTW creates a pseudo-population without association between treatment and prior cluster characteristics. 
Typically, $\eta^*$ of Assumption~\ref{prop} and $\xi^*$ of Assumption~\ref{propnum} are estimated first, using standard software for logistic regression, pooling the treatment times~$j$; this tradition is followed below. Standard software for logistic regression solves the score equations for $\eta^*$: $P_K U_{2k}(\eta)=0$, with 
\begin{equation} \label{U2} U_{2k}=\sum_{j=1}^{J-1} Z_{kj} (A_{kj}-p_{kj}(\eta)),
\end{equation}
where $Z_{kj}$ is the vector of cluster-level predictors of treatment $A_{kj}$, and $P_K$ indicating an average over the $K$ clusters.
Because of Assumption~\ref{prop}, $EU_{2k}(\eta^*)=0$ at the true $\eta^*$. Similar estimating equations identify $\xi^*$, needed for the stabilized weights.
Then, IPTW of MSMs estimates the parameter of interest $\beta^*$ by solving the estimating equations
\begin{equation}\label{IPTWMSM}P_K U_{1k}(\beta,\hat{\eta},\hat{\xi})=0, \;\;\;\;\;\;\;\;\;\text{with} 
\end{equation}
\begin{equation}\label{U1}
U_{1k}(\beta,\eta,\xi)=\sum_{i=1}^{n_k}\sum_{j=1}^J\sum_{\overline{a}_{j-1}} 1_{\overline{A}_{kj-1}=\overline{a}_{j-1}}
w_{kj}\left(\frac{\partial}{\partial \beta} \mu_{kij}(X_{ki},\overline{a}_{j-1};\beta)\right)^\top \frac{(Y_{kij}-\mu_{kij}(X_{ki},\overline{a}_{j-1};\beta))}{V\bigl(X_{ki},\overline{a}_{j-1};\beta\bigr)},
\end{equation}
\begin{equation}\label{stabweights}
\text{and}\;\;\;\;\;\;\;\;\;\;\;\;\; w_{kj}=\frac{\prod_{m=0}^{j-1} P(A_{km}=a_{m}|X_{k},\overline{A}_{km-1}=\overline{a}_{m-1};\xi)}{\prod_{m=0}^{j-1} P(A_{km}=a_{m}|\overline{L}_{km},\overline{A}_{km-1}=\overline{a}_{m-1};\eta)},
\end{equation}
with $\eta$ the nuisance parameters of the propensity score model of Assumption~\ref{prop}, $\xi$ the nuisance parameters of Assumption~\ref{propnum}, and $X_k$ also included in the denominator as it is part of $L_{k0}$. Thus, IPTW of MSMs estimates $\beta^*$ by plugging in $\hat{\eta}$ and $\hat{\xi}$, then uses additional software to obtain $\hat{\beta}$ solving equation~(\ref{IPTWMSM}). The weights $w_{kj}$ in equation~(\ref{stabweights}) are called stabilized weights. 
Only baseline covariates included in the prediction model $\mu_{kij}(X_{ki},\overline{a}_{j-1};\beta)$ for the means (or not predictive of the means) can be included in the numerator. Stabilizing is not necessary; if the numerator is replaced by $1$ the resulting weights are called unstabilized weights. Stabilized weights are often used to increase precision. 

In settings with stabilized weights and $X_{ki}=L_{ki0}$, there is no need to model $A_{k0}$: the probability of $A_{k0}$ is the same given $X_{k}$ as given $L_{k0}$, so the numerator and denominator contribution of $A_{k0}$ cancel in equation~(\ref{stabweights}), leading to a weight of $1$ for $A_{k0}$; then,
\begin{equation}\label{stabweights2}
w_{kj}=\frac{\prod_{m=1}^{j-1} P(A_{km}=a_{m}|X_{k},\overline{A}_{km-1}=\overline{a}_{m-1};\xi)}{\prod_{m=1}^{j-1} P(A_{km}=a_{m}|\overline{L}_{km},\overline{A}_{km-1}=\overline{a}_{m-1};\eta)}.
\end{equation}
From equation~(\ref{stabweights2}), in such settings the variance correction term only plays a role for the post-baseline treatments $A_{k1}$ onwards. Unstabilized weights can also start with $A_{k1}$ in this setting, to decrease variation in the weights. If $X_{ki}$ is a true subset of the baseline covariates $L_{ki0}$, there is weighting also with respect to $A_{k0}$, even when the weights are stabilized. 




Web~Appendix~A proves that at the true $(\beta^*,\eta^*,\xi^*)$, each of the terms in equation~(\ref{U1}) has expectation $0$. This proof of Theorem~A.1 is similar to e.g.\ \cite{Rotnetal2007} and \cite{Michaelsafe}, censoring clusters once they go off treatment strategy $\overline{a}_{j-1}$.  


The estimating equations for $\beta^*$, $\eta^*$, and $\xi^*$ can be stacked (similar to for example \citeauthor{Victor}, \citeyear{Victor}), resulting in
\vspace*{-1.1cm}
\begin{equation}\label{EEjoint}\;\;\;\;\;\;\;\;\;\;\;\;\;\;\;\;\;\;\;\;\;\;\;\;\;\;\;\;\;\;\;\;\;\;P_K\bigl(\begin{array}{ccc} U_{1k}^\top(\beta,\eta,\xi)&U_{2k}^\top(\eta)&U_{3k}^\top(\xi)\end{array}\bigr)^\top=0. \end{equation}
Solving equation~(\ref{EEjoint}) for $(\beta,\eta,\xi)$ leads to the same estimators $(\hat{\beta},\hat{\eta},\hat{\xi})$ as solving equation~(\ref{IPTWMSM}), since the second set of estimating equations in (\ref{EEjoint}) determines $\hat{\eta}$ and the third determines $\hat{\xi}$. Thus, general theory from \cite{Vaart}, Theorems~5.9 and~5.21, shows that under regularity conditions, $(\hat{\beta},\hat{\eta},\hat{\xi})$ is consistent and asymptotically normal.
Below, for ease of exposition, $\xi$ is ignored since $\xi$ can be incorporated in $\beta$. Hence, the exposition below uses
\begin{equation}\label{EEs}P_K\bigl(\begin{array}{cc} U_{1k}^\top(\beta,\eta)&U_{2k}^\top(\eta)\end{array}\bigr)^\top=0.\end{equation}

\section{Marginal Structural Models (MSMs): variance derivations}\label{MSMVAR}

\subsection{Variance derivations: a Taylor expansion}\label{Taylor}

The Middle Value Theorem or a Taylor expansion on equation~(\ref{EEs}) leads to
\begin{eqnarray*}0&=&P_K\bigl(\begin{array}{cc} U_{1k}^\top(\hat{\beta},\hat{\eta})& U_{2k}^\top(\hat{\eta})\end{array}\bigr)^\top\\
&=&P_K\left(\begin{array}{c} U_{1k}(\beta^*,\eta^*)\\U_{2k}(\eta^*)\end{array}\right)+
\left(\left.\frac{\partial}{\partial(\beta,\eta)}\right|_{(\tilde{\beta},\tilde{\eta})}P_K\left(\begin{array}{c} U_{1k}(\beta,\eta)\\U_{2k}(\eta)\end{array}\right)\right)
\left(\begin{array}{c}\hat{\beta}-\beta^*\\\hat{\eta}-\eta^*\end{array}\right),
\end{eqnarray*}
with $\tilde{\beta}$, $\tilde{\eta}$ between $\beta^*$, $\eta^*$ and $\hat{\beta}$, $\hat{\eta}$, possibly different in each row. Hence
\begin{equation}\label{betahat}
\sqrt{K}\left(\begin{array}{c}\hat{\beta}-\beta^*\\\hat{\eta}-\eta^*\end{array}\right)
=-\left(\left.\frac{\partial}{\partial(\beta,\eta)}\right|_{(\tilde{\beta},\tilde{\eta})}P_K\left(\begin{array}{c} U_{1k}(\beta,\eta)\\U_{2k}(\eta)\end{array}\right)\right)^{-1}\sqrt{K}P_K\left(\begin{array}{c} U_{1k}(\beta^*,\eta^*)\\U_{2k}(\eta^*)\end{array}\right).
\end{equation}
Since $(\hat{\beta},\hat{\eta})$ is consistent, so is $(\tilde{\beta},\tilde{\eta})$, and
\begin{equation}\label{derivative1}
\left.\frac{\partial}{\partial(\beta,\eta)}\right|_{(\tilde{\beta},\tilde{\eta})}P_K\left(\begin{array}{c} U_{1k}(\beta,\eta)\\U_{2k}(\eta)\end{array}\right)
\overset{P}{\to} E\left(\left.\frac{\partial}{\partial(\beta,\eta)}\right|_{{(\beta^*,\eta^*})}\left(\begin{array}{c} U_{1k}(\beta,\eta)\\U_{2k}(\eta)\end{array}\right)\right),
\end{equation}
essentially since $(U_{1k},U_{2k})$ is a bounded, continuously differentiable function of $(\beta,\eta)$ (see Web~Appendix~A Theorem~A.2).
\begin{eqnarray*}E\left(\frac{\partial}{\partial(\beta,\eta)}\left(\begin{array}{c} U_{1k}(\beta,\eta)\\U_{2k}(\eta)\end{array}\right)\right)
&=&\left(\begin{array}{cc}E\left(\frac{\partial}{\partial \beta}U_{1k}(\beta,\eta)\right) & E\left(\frac{\partial}{\partial \eta}U_{1k}(\beta,\eta)\right)\\
0 & E\left(\frac{\partial}{\partial \eta}U_{2k}(\eta)\right)\end{array}\right),
\end{eqnarray*}
so that (Partition Inverse Formula, this can easily be verified)
\begin{eqnarray*}\left(E\frac{\partial}{\partial(\beta,\eta)}\left(\begin{array}{c} U_{1k}(\beta,\eta)\\U_{2k}(\eta)\end{array}\right)\right)^{-1}
&=&\left(\begin{array}{cc}\left(E\frac{\partial}{\partial \beta}U_{1k}(\beta,\eta)\right)^{-1} & -B\\
0 & \left(E\frac{\partial}{\partial \eta}U_{2k}(\eta)\right)^{-1}\end{array}\right),
\end{eqnarray*}
\begin{equation*}{\rm with}\;\;\;\;\;\;\;\;\;\;\;\;\;\;\;\;\;\;B=\Bigl(E\frac{\partial}{\partial \beta}U_{1k}(\beta,\eta)\Bigr)^{-1}\Bigl(E\frac{\partial}{\partial \eta}U_{1k}(\beta,\eta)\Bigr)\Bigl(E\frac{\partial}{\partial \eta}U_{2k}(\eta)\Bigr)^{-1}.\;\;\;\;\;\;\;\;\;\;\;\;\;\;\;\;\;\;\;\;\;\;\;\;
\end{equation*}
Combining with equation~(\ref{betahat}) shows that the estimator $\hat{\beta}$ satisfies
\begin{eqnarray}
\lefteqn{\sqrt{K}\bigl(\hat{\beta}-\beta^*\bigr)}\label{betahatminbetamat}\\
&=&\Bigl(E\frac{\partial}{\partial \beta}U_{1k}(\beta,\eta)\Bigr)^{-1}\Bigl(\begin{array}{cc}-1 & \Bigl(E\frac{\partial}{\partial \eta}U_{1k}(\beta,\eta)\Bigr)\Bigl(E\frac{\partial}{\partial \eta}U_{2k}(\eta)\Bigr)^{-1}\end{array}\Bigr)\sqrt{K}P_K\left(\begin{array}{c} U_{1k} \\ U_{2k}\end{array}\right)+o_P(1),
\nonumber
\end{eqnarray}
so that
\begin{eqnarray}
\lefteqn{\sqrt{K}\bigl(\hat{\beta}-\beta^*\bigr)}\label{betahatminbeta-g}\\
&=&\Bigl(E\frac{\partial}{\partial \beta}U_{1k}(\beta,\eta)\Bigr)^{-1}\sqrt{K}\Bigl(-P_K U_{1k}+\Bigl(E\frac{\partial}{\partial \eta}U_{1k}(\beta,\eta)\Bigr) 
\Bigl(E\frac{\partial}{\partial \eta}U_{2k}(\eta)\Bigr)^{-1}P_KU_{2k}\Bigr)+o_P(1).\nonumber
\end{eqnarray}
The first term of the variance of $\hat{\beta}$, that is,
\begin{eqnarray*}
VAR\Bigl(\Bigl(E\frac{\partial}{\partial \beta}U_{1k}(\beta,\eta)\Bigr)^{-1}\bigl(-P_K U_{1k}\bigr) \Bigr)
=\frac{1}{K}\Bigl(E\frac{\partial}{\partial \beta}U_{1k}(\beta,\eta)\Bigr)^{-1}EU_{1k}^{\otimes 2} \Bigl(E\frac{\partial}{\partial \beta}U_{1k}(\beta,\eta)\Bigr)^{-1\,\top},
\end{eqnarray*}
where $EU_{1k}^{\otimes 2}=E(U_{1k}(\beta,\eta)U_{1k}(\beta,\eta)^\top)$, is the result that most software will provide as the ``sandwich estimator'' (or robust estimator) for the variance of $\hat{\beta}$ when the estimated weights are provided to solve equation~(\ref{EEs}) or equivalently equation~(\ref{IPTWMSM}). 

The remainder of Section~\ref{MSMVAR} focuses on the correction term, needed to adjust the sandwich estimator of the variance ignoring estimation of the weights to obtain a consistent estimator for the variance adjusting for estimation of the weights.

\subsection{Variance derivations: $E\frac{\partial}{\partial \eta}U_{1k}(\beta,\eta)$}\label{Projident}

Equation~(\ref{betahatminbeta-g}) depends on $E\frac{\partial}{\partial \eta}U_{1k}(\beta,\eta)$.
For settings with iid observations and time-dependent censoring, \cite{RR95} used
\vspace{-1.1cm}
\begin{equation}\label{U1der-g}
\;\;\;\;\;\;\;\;\;\;\;\;\;\;\;\;\;\;\;\;\;\;\;\;\;\;\;\;\;\;\;\;\;\;\;\;\;\;\;\;\;\;\;\;\;\;
E\frac{\partial}{\partial \eta}U_{1k}(\beta,\eta)=-E\bigl(U_{1k}U_{2k}^\top\bigr).
\end{equation}
Web~Appendix~A Theorem~A.3 provides a basic derivation of equation~(\ref{U1der-g}) for our setting. 

\subsection{MSMs: ignoring estimation of the weights leads to conservative inference}

The results of Sections~\ref{Taylor} and~\ref{Projident} imply that the sandwich estimator of the variance ignoring estimation of the weights leads to conservative inference, as follows.
\begin{equation}\label{g-asdsn}
\sqrt{K}\bigl(\hat{\beta}-\beta^*\bigr)
=\Bigl(E\frac{\partial}{\partial \beta}U_{1k}(\beta,\eta)\Bigr)^{-1}\sqrt{K}\Bigl(-P_K U_{1k}+\bigl(EU_{1k}U_{2k}^\top\bigr)
\Bigl(E U_{2k}^{\otimes 2}\Bigr)^{-1}P_KU_{2k}\Bigr)+o_P(1),
\end{equation}
from combining equations~(\ref{betahatminbeta-g}) and (\ref{U1der-g}), and using that
$E\frac{\partial}{\partial \eta}U_{2k}(\eta)=-EU_{2k}^{\otimes 2}$,
which follows from a partial Fisher information argument (or Web-appendix~A Theorem~A.4). 

Web-appendix~A Theorem~A.5 derives the asymptotic variance of $\hat{\beta}$ using equation~(\ref{g-asdsn}), implying that for large $K$ the variance of $\hat{\beta}$ is approximately equal to
\begin{equation}\label{g-asvar}
\frac{1}{K}\Bigl(E\frac{\partial}{\partial \beta}U_{1k}(\beta,\eta)\Bigr)^{-1}\Bigl(EU_{1k}^{\otimes 2}
-E\bigl(U_{1k}U_{2k}^\top\bigr)
\Bigl(EU_{2k}^{\otimes 2}\Bigr)^{-1}\bigl(EU_{1k}U_{2k}^\top\bigr)^\top\Bigr)\Bigl(E\frac{\partial}{\partial \beta}U_{1k}(\beta,\eta)\Bigr)^{-1\,\top}.
\end{equation}
An estimator for the first term in this variance (\ref{g-asvar}),
\begin{equation}\label{cons}
\left(\sum_{k=1}^K \left.\frac{\partial}{\partial \beta}\right|_{\hat{\beta}} U_{1k}(\beta,\hat{\eta})\right)^{-1} \left(\sum_{k=1}^K U_{1k}(\hat{\beta},\hat{\eta})^{\otimes 2}
\right)
\left(\sum_{k=1}^K \left.\frac{\partial}{\partial \beta}\right|_{\hat{\beta}}U_{1k}(\beta,\hat{\eta})\right)^{-1\top},
\end{equation}
equals the sandwich estimator of the variance estimator often provided by standard software (using a weight statement and ignoring estimation of the weights) to calculate $\hat{\beta}$.

The term subtracted in the variance (\ref{g-asvar}) is positive semi-definite: $\left(EU_{2k}^{\otimes 2}\right)^{-1}$ is the limiting variance-covariance matrix of $\hat{\eta}$, so a variance-covariance matrix of some random vector $Z$ which is positive semi-definite, and so the subtracted term
\begin{equation}\label{subtr}
\frac{1}{K}\Bigl(E\frac{\partial}{\partial \beta}U_{1k}(\beta,\eta)\Bigr)^{-1}E\bigl(U_{1k}U_{2k}^\top\bigr)
\Bigl(EU_{2k}^{\otimes 2}\Bigr)^{-1}\bigl(EU_{1k}U_{2k}^\top\bigr)^\top \Bigl(E\frac{\partial}{\partial \beta}U_{1k}(\beta,\eta)\Bigr)^{-1\,\top}
\end{equation}
is $1/K$ times the variance-covariance matrix of $\bigl(E\frac{\partial}{\partial \beta}U_{1k}(\beta,\eta)\bigr)^{-1} \bigl(EU_{1k}U_{2k}^\top\bigr)Z$, which must then also be positive semi-definite.  

The variance correction term is positive semi-definite, so ignoring estimation of the weights leads to conservative inference. The projection argument in Theorem~A.6 also shows this.

\section{Implementation}

The conservative estimator of the variance is known to regularly underestimate the true finite sample variance in the absence of estimated weights. The term that is subtracted to obtain the consistent estimator of the variance is positive definite no matter whether it is needed or not. Therefore, Web-appendix~B provides finite sample corrections.

Web-appendix~C provides information on the code to implement all variance estimators described in this article.

\section{When can one expect a true gain, and when not?}\label{GainSection}

It is known that when fitting MSMs, including a predictor of the outcome but not the treatment has the potential to increase precision (\cite{Landr} explain this for simple means). 
Appendix~E shows this is also the case for MSMs. Suppose that for each $j$, treatment $A_{kj}$ is not predicted by the non-treatment variables in the propensity score model $Z_{kj}$ given $\bigl(X_{k},\overline{A}_{kj-1}\bigr)$, but $Z^{(\overline{a}_{j})}_{km}$ is correlated with $Y_{kij}^{(\overline{a}_{j})}$ given $X_{k}$ for some $m<j$. Then, Appendix~E shows that including $Z_{kj}$ in the propensity score model for $A_{kj}$ can be expected to lead to gains in precision. This inclusion does not change the true propensity score or hence $U_{1k}\bigl(\beta^*,\eta^*\bigr)$ or its derivative with respect to $\beta$, so the conservative estimator of the variance of equation~(\ref{cons}) does not pick up this gain. The consistent estimator of the variance, by its consistency, does pick up this gain, and therefore including the correction term must lead to an efficiency gain. The simulations presented in Table~\ref{tabWhenGain} confirm this.

If only $X_k$ and not the time-dependent covariates $Z_{kj}$ are true predictors of the propensity score, and $X_k$ is included in the outcome model, weighting is not needed and in most cases will lead to decreased precision of the MSM parameter estimator. However, if one is not very convinced that there is no confounding by indication over time, Appendix~E shows that one can expect better precision including predictors of just the outcomes than predictors of just the propensity score in the treatment prediction model. These time-dependent predictors of the outcome can often not be included in the Marginal Structural Model (MSM) itself, as they might well be predicted by prior treatments.


When including predictors $Z$ of both the treatment and the outcome in the propensity score, Appendix~D shows that gains can also be expected from using the consistent estimator of the variance instead of the conservative estimator of the variance that ignores estimation of the weights, if the time-dependent predictors $Z$ in the treatment prediction model are correlated with future outcomes $Y$ under the same treatment regimen. 

Including a predictor $Z$ of the treatment but not the outcome in the propensity score is not needed for consistency of $\hat{\beta}$, and often leads to efficiency loss (\cite{Landr} provides references). Appendix~F proves that in this setting, that is, if for all $j$,
$Y_{kij}^{(\overline{a})} \cip \overline{Z}^{(\overline{a})}_{kj-1}\mid X_{k}$,
there is no asymptotic gain from using the consistent estimator of the variance.

Last, if the covariate predictors in the treatment model are all included in the outcome model, the model was unnecessarily weighted, most likely leading to sub-par precision.

\section{Simulation study}\label{Simulation}


This simulation study evaluates the performance of estimators of the variance in clustered data settings with a continuous outcome modeled with a GEE with an identity link function (multiple linear regression). The MSM of Assumption~\ref{MSM} is estimated using IPTW. Per scenario, 2,000 datasets were simulated, so confidence interval coverage can be expected to be between 94\% and 96\% 95\% of the time. 
\begin{itemize}
\item Participants grouped into $K=400$ clusters of size 3. A cluster-level error term $b_k \sim {\cal N}(0,0.25)$ for each cluster $k$. 
A (centered) cluster-level predictor of the outcome but not the treatment, $L_{k0}\sim Uniform[-0.5,0.5]$.
\item Visit 0 (Baseline): Cluster-level treatment $A_{k0} \sim \text{Bernoulli}(0.5)$. Because most trials use block randomization, 200 clusters $k$ were assigned $A_{k0}=0$ and 200 clusters $A_{k0}=1$.
\item Three independent participant-level error terms: $\epsilon_{ki}\sim {\cal N}(0,0.8)$, $\epsilon_{ki1} \sim {\cal N}(0,0.2)$ and $\epsilon_{ki2} \sim {\cal N}(0,0.2)$. 
\item Visit 1: Observed outcomes $Y_{ki1}= \beta_0  +\beta_{1} A_{k0}+3L_{k0}+b_k + \epsilon_{ki}+\epsilon_{ki1}$ with $\bigl(\beta_0,\beta_1\bigr) = \bigl(0.25, -1\bigr)$. Let $\tilde{Y}_{k1} = \sum_{i=1}^{n_k} Y_{ki1}/n_k$ be the average outcome in cluster $k$ at time 1. Treatment $A_{k1}$ $\sim$ $\text{Bernoulli}(p_{a1})$ with $p_{a1}=P\bigl(A_{k1}=1\bigr)=\text{expit}\bigl(\eta_0+\eta_1\tilde{Y}_{k1}+\eta_2 A_{k0}\bigr)$, with $\pmb \eta = \bigl(-0.05, 0.5, 0.1\bigr)$.  
\item Visit 2: Observed outcomes $Y_{ki2}= \beta_0  +\beta_{1} A_{k0}+\beta_2 A_{k1}+3L_{k0}+ b_k +\epsilon_{ki}+ \epsilon_{ki2}$, with $\bigl(\beta_0,\beta_1\bigr)$ as for visit~1 and $\beta_2=-1$.
\end{itemize}
With VAR($L_{k0}$)=$1/12$, the intra-cluster correlation within cluster is $(0.25+3/12)/(0.25+3/12+1)=1/3$. At time~1, there are 2 potential outcomes for each participant: $Y_{ki1}^{(a_{k0}=1)}$ and $Y_{ki1}^{(a_{k0}=0)}$. At time~2 there are 4, as the time~2 outcomes depend on both $a_0$ and $a_1$. 


The MSM fitted is the unconditional model,
$
E\bigl(Y_{kij}^{(a_0,a_1)}\bigr)=\beta_0+\beta_1 a_{0}+ \beta_2 a_1\, 1_{j=2}$.
This MSM is fitted using IPTW as described in Section~\ref{EEsection}. Because treatment $A_{k0}$ at time $0$ is randomized, no weighting is needed for $A_{k0}$. For the denominator of the weights, the probability of treatment $A_{k1}$ is fit using a logistic regression model with predictors $\tilde{Y}_{k1}$ and $A_{k0}$. The unstabilized weight at time $j=2$ is $w_{k1}=1/\hat{P}\bigl(A_{k1}=a_{k1}\mid \tilde{Y}_{k1},A_{k0}\bigr)$. 

The stabilized weight at time $j=2$ is
\vspace{-1.1cm}
\begin{equation} 
\;\;\;\;\;\;\;\;\;\;\;\;\;\;\;\;\;\;\;\;\;\;\;\;\;\;\;\;\;\;\;\;\;
sw_{k1}=\frac{\hat{P}(A_{k1}=a_{k1}|A_{k0})}{\hat{P}(A_{k1}=a_{k1}|\tilde{Y}_{k1},A_{k0})}.
\label{stabweightssim}
\end{equation}
For the numerator of the weights, the probability of treatment $A_{k1}$ is fit using a logistic regression model with only predictor $A_{k0}$. 
$L_{k0}$ cannot be included in the numerator of the weights because the MSM fitted does not condition on $L_{k0}$. 


\vspace{-0.3cm}
\begin{table}[!htp]
    \centering
    \caption{Simulation results for K=400, standard simulation setting}
   \includegraphics[width=1\linewidth]{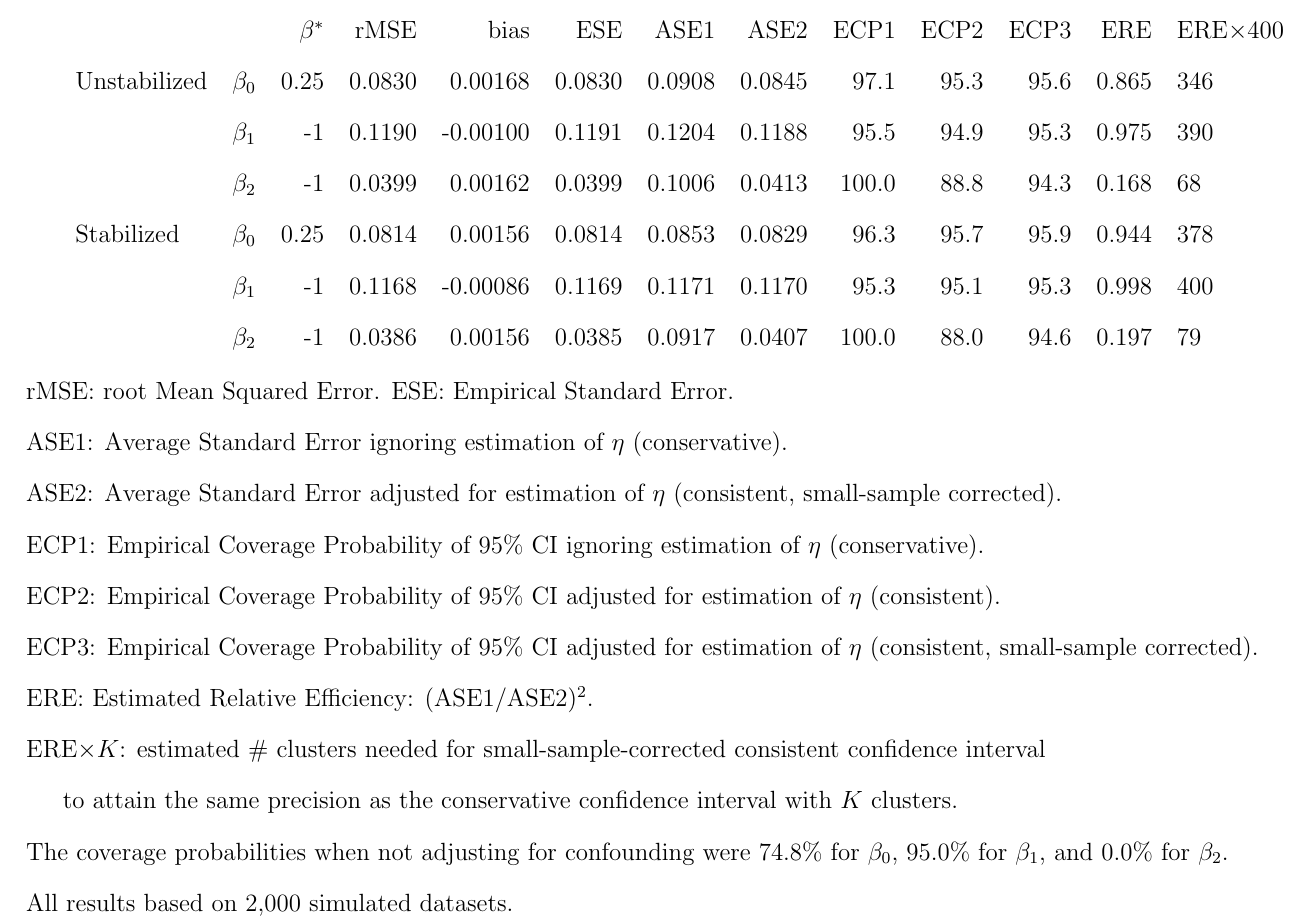}
     \label{tab:K400}
\end{table}

\vspace{-0.3cm}
Table~\ref{tab:K400} reports the root Mean Squared Error (rMSE), the average (conservative) sandwich estimator-based estimator of the standard error (ignoring estimation of the weights; ASE1), the average small-sample-corrected consistent estimator of the standard error (accounting for estimation of the weights; ASE2), and for both ASE1 and ASE2 the empirical coverage probability of the resulting 95\% confidence intervals (ECP1 and ECP3). Table~1 also reports the Estimated Relative Efficiency (ERE) of the conservative estimator of the variance relative to the consistent small-sample-corrected estimator of the variance. ERE$\times 400$ is the number of clusters needed when using this consistent estimator of the variance, to obtain the same precision as the conservative estimator of the variance based on 400 clusters. Table~\ref{tab:K400} shows considerable efficiency gains from using the consistent estimator of the variance especially for estimating $\beta_2$. This makes intuitive sense since $A_0$ is not confounded here.
Web~Appendix~G.4 presents details of the implementation.


Table~\ref{tabWhenGain} reports simulation scenarios with varying degrees of confounding, with $K=800$ clusters to improve stability of the simulations. If $Y_{kj}$ predicts future $A_{km}$, the stronger the $Y_{kij}$ are related over time $j$, the more gain from estimating $\eta$. If weighting is not needed because $\overline{Y}_{k1}$ does not predict $A_{k2}$, Table~\ref{tabWhenGain} shows there can still be gains from estimating $\eta$. In the other scenario where weighting is not needed, if the covariates $Z$ in the treatment model do not predict future $Y^{(\overline{a})}$ given $X_k$ (Section~\ref{GainSection}), Table~\ref{tabWhenGain} confirms there is no gain from estimating $\eta$. Table~\ref{tabZnotY} presents details on the latter simulation scenario.
\begin{table}[!htp]
    \centering
    \caption{True gains versus no true gains: $K=800$ simulation results}
    \includegraphics[width=1.0\linewidth]{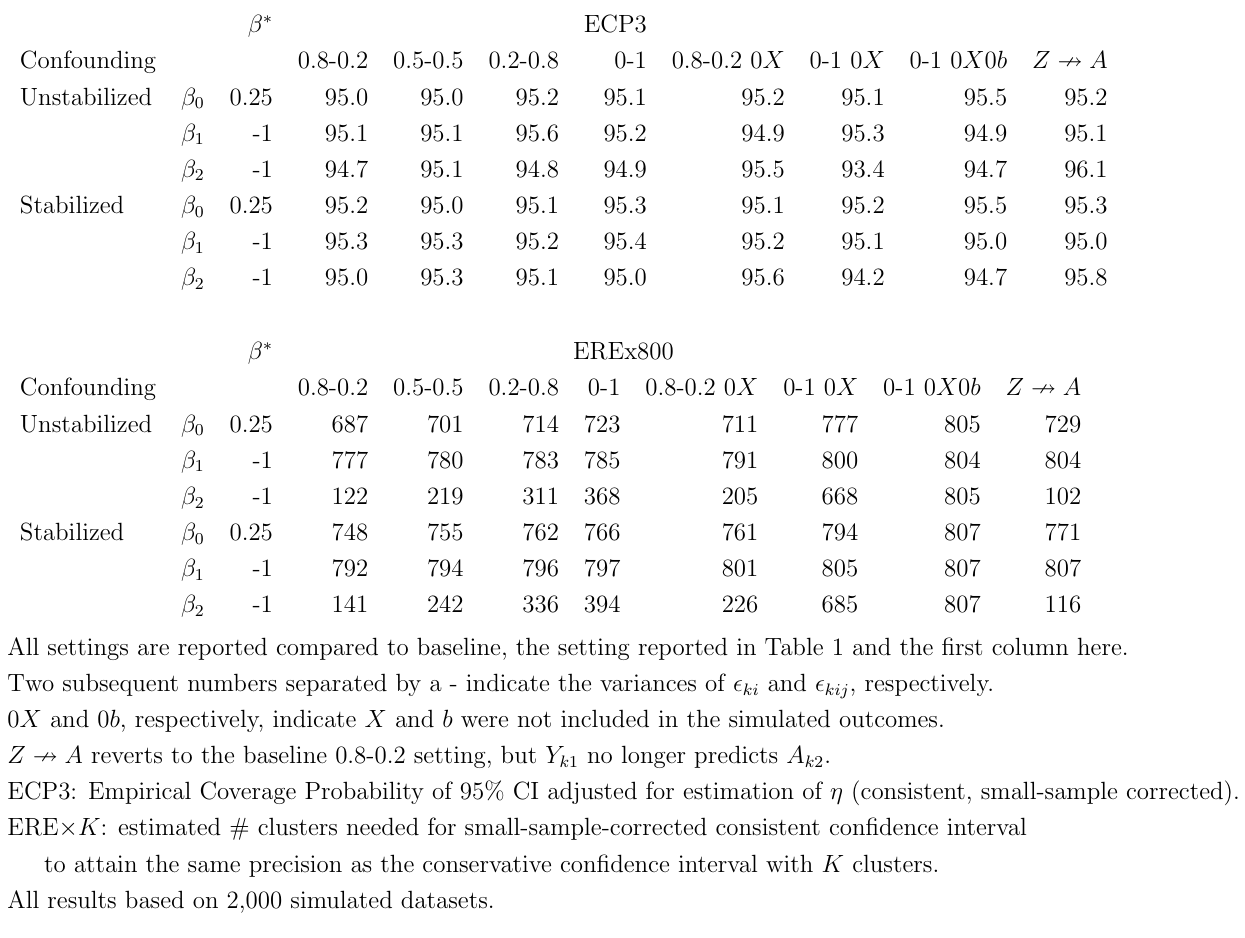}
    \label{tabWhenGain}
\end{table}
\vspace{-0.7cm}
\begin{table}[!htp]
    \centering
    \caption{No gain when $\overline{Z}^{(\overline{a})}$ does not predict $\overline{Y}^{(\overline{a})}$: $K=800$ simulation results}
    \includegraphics[width=1.0\linewidth]{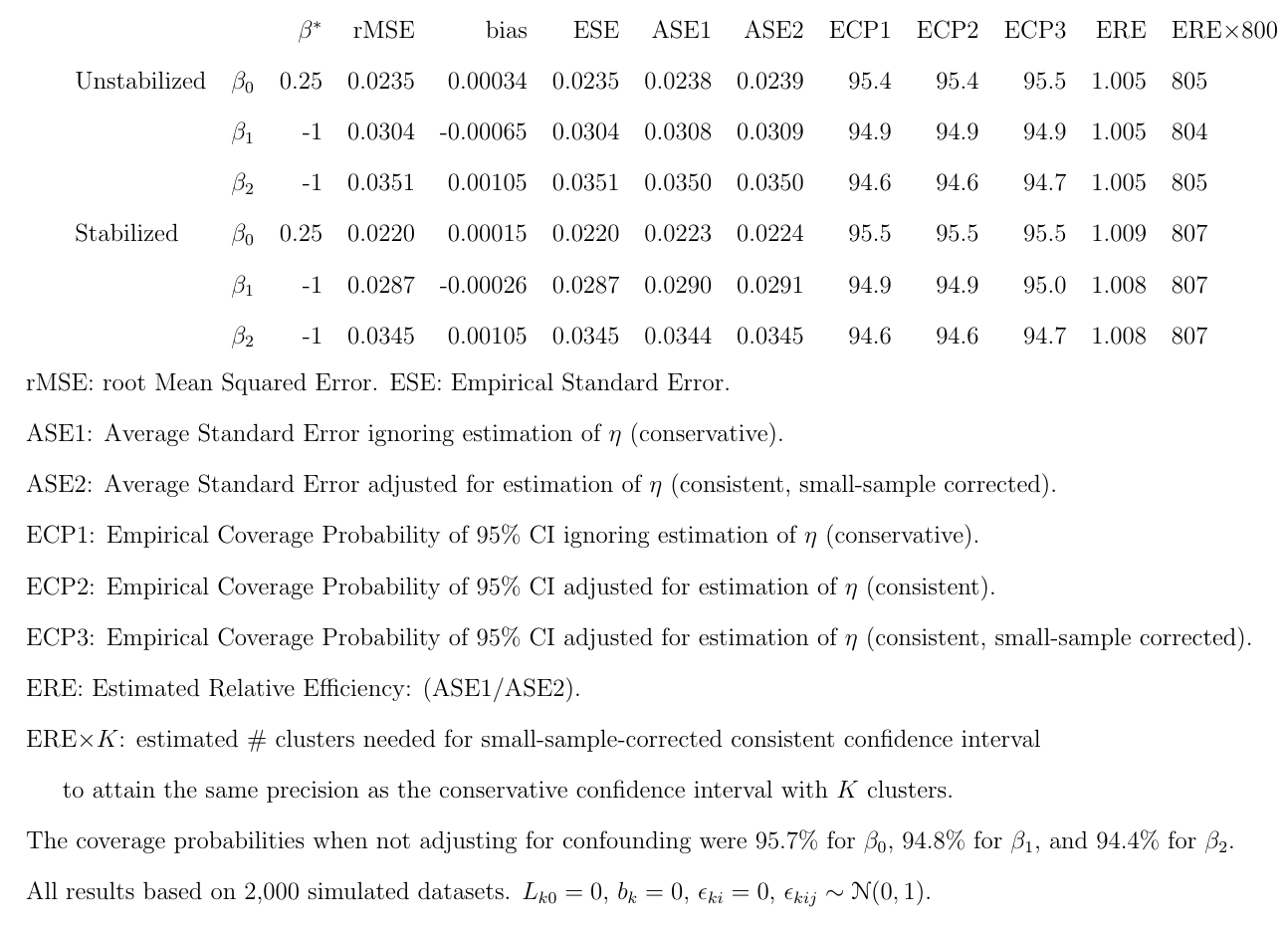}
    \label{tabZnotY}
\end{table}

\vspace{-0.3cm}
Web~Appendix~G.4 describes three additional simulation settings. 
Throughout, the simulations show substantially increased precision from using the consistent variance for the parameters most affected by IPTW. Moreover, even for the number of clusters as large as 800, to attain acceptable coverage it is important to use finite sample corrections.

\section{HPTN 037: Peer education sessions encouraging safer behavior to prevent HIV transmission}\label{Application}

HPTN 037 was a network randomized study in Philadelphia that assessed how repeated peer education affects drug use behavior. HPTN 037 aimed to reduce HIV incidence. Due to the low number of seroconversions, we assessed injection drug use behavior. People who were first recruited into HPTN 037 are called indices, and a cluster (also called a network) is defined as the index and their enrolled contacts, who were their sexual or drug user partners. Indices were randomized to intervention versus control. Indices and their enrolled peers in both arms received basic HIV counseling and testing enhanced with interactive risk reduction counseling (\cite{latkin2009efficacy}, \cite{smith2017evaluating}). Indices randomized to the intervention arm additionally received peer educator training encouraging safer drug use and sexual behavior to reduce HIV transmission, and were trained to share their HIV prevention knowledge with their peers. Thus, intervention occurred at the group- or cluster level. 

We assume that observations from different clusters are independent; that is, we assume that the clusters, in this case the index participants and their enrolled peers, are not connected or overlapping. Visits took place at 0, 6, 12, 18, 24, and 30 months ($J=5$). 

The outcome model conditional on $X_{ki}$, the baseline covariates in cluster $k$ of importance to the outcome of participant $i$, with a log link for the binary outcomes $Y$, is
\begin{eqnarray}
\label{eq:msm}
{E}\!\left[Y_{kij}^{(\overline{a}_{j-1})}\mid X_{k}\right]
&=&\mu_{kij}(X_{k},\overline{a}_{j-1};\beta)
=\exp\!\big\{ \beta_0 + \beta_1 a_0 + \beta_2 a_{j-1}\cdot 1_{j>1} +\beta_3^\top X_{ki}\big\}\nonumber\\
&=& \exp\!\big\{\beta^TS_{ki}\big\}
\end{eqnarray}
\begin{equation*}
\text{with } S_{ki}=\bigl(\begin{array}{cccc} 1 & a_0 & a_{j-1}\cdot 1_{j>1} & X^\top_{ki}\end{array}\bigr)^\top, \text{ so } \;\;\;\;\;\;\;\;\;\;\;\;\;\;\;\;\;\frac{\partial}{\partial\beta}\mu_{kij}=\mu_{kij}\,S_{ki},\;\;\;\;\;\;\;\;\;\;\;\;\;\;\;\;\;\;\;\;\;\;\;\;\;\;\;\;\;\;\;\;\;\;\;\;\;\;\;\;\;\;\;\;\;\;\;\;\;\;\;\;\;\;
\end{equation*}
where $X_{ki}$ can have entries at both the individual- and cluster level. Inclusion of baseline individual covariates is not required for exchangeability but could improve precision.

Indices randomized to control did not have access to the intervention. Thus, in HPTN~037 the weights are equal to $1$ in the control arm. Weighting is only relevant in the intervention arm. The models for the weights are therefore fit in only the intervention clusters. Indices in the intervention arm attended an initial training and were expected to attend 2 booster trainings, at 6 and 12 months. 
Only clusters with indices attending the baseline visit were included in the study, and we therefore assumed that all indices in the intervention arm completed the initial training. Not all indices attended all booster trainings, leading to differences in post-baseline interventions (peer education trainings) in the intervention arm. 

Following equation~(\ref{EErndalt}), the IPTW GEE estimating equations used are
\begin{eqnarray}\label{U1appl}
U_{1k}(\beta,\eta,\xi)&=&\sum_{i=1}^{n_k}\sum_{j=1}^J\sum_{\overline{a}_{j-1}} 1_{\overline{A}_{kj-1}=\overline{a}_{j-1}}
w_{kj}\left(\frac{\partial}{\partial \beta} \mu_{kij}(X_{ki},\overline{a}_{j-1};\beta)\right)^\top\cdot\;\;\;\;\;\;\;\; \nonumber\\
&&\;\;\;\;\;\;\;\;\cdot \frac{(Y_{kij}-\mu_{kij}(X_{ki},\overline{a}_{j-1};\beta))}{\mu_{kij}(X_{ki},\overline{a}_{j-1};\beta)(1-\mu_{kij}(X_{ki},\overline{a}_{j-1};\beta))}\nonumber\\
&=&\sum_{i=1}^{n_k}\sum_{j=1}^J\sum_{\overline{a}_{j-1}} 1_{\overline{A}_{kj-1}=\overline{a}_{j-1}}
w_{kj} Z_{kij}\frac{(Y_{kij}-\mu_{kij}(X_{ki},\overline{a}_{j-1};\beta))}{1-\mu_{kij}(X_{ki},\overline{a}_{j-1};\beta)},
\end{eqnarray}
\begin{eqnarray*}
{\rm so}\;\;E \frac{\partial}{\partial \beta} U_{1k}(\beta,\eta,\xi)&=&
- 
E \sum_{i=1}^{n_k}\sum_{j=1}^J\sum_{\overline{a}_{j-1}} 1_{\overline{A}_{kj-1}=\overline{a}_{j-1}}
w_{kj} Z_{kij}\frac{\frac{\partial}{\partial \beta}\mu_{kij}(X_{ki},\overline{a}_{j-1};\beta))}{1-\mu_{kij}(X_{ki},\overline{a}_{j-1};\beta)}\\
&=&- 
E \sum_{i=1}^{n_k}\sum_{j=1}^J\sum_{\overline{a}_{j-1}} 1_{\overline{A}_{kj-1}=\overline{a}_{j-1}}
w_{kj} Z_{kij}Z_{kij}^{\top}\frac{\mu_{kij}(X_{ki},\overline{a}_{j-1};\beta))}{1-\mu_{kij}(X_{ki},\overline{a}_{j-1};\beta)},
\end{eqnarray*}
the first line from equation~(A.1): the denominator in~(\ref{U1appl}) only depends on $\bigl(X_{ki},\overline{a}_{j-1}\bigr)$. 


\cite{hernandez2024overall} and \cite{buchanan2024assessing} assessed overall effects in HPTN~037, using the conservative sandwich estimator of the variance ignoring estimation of the weights. Interventions occurred when the index attended a visit during which the training was delivered. We therefore assume that the intervention at each time depends on \emph{past} covariates (including outcomes) and study interventions, in contrast to most of the literature on MSMs (\cite{MSM1}, \cite{MSM2}) and hence also Sections~\ref{EEsection} and~\ref{MSMVAR}, where treatment depends on past \emph{and current} covariates immediately preceding the treatment. If the index missed their visit, such current covariates were not observed. Typically, the covariates assessed correspond to a 1-month to 6-month window prior to the visit.

The outcome regression model $\mu_{kij}(X_{ki},\overline{a}_{j-1};\beta)$ is assumed to include all baseline confounders ($X_{ki}=L_{ki0}$), so that stabilizing the weights leads to a weight of $1$ for the baseline treatment $A_{k0}$. Because we cannot rule out possibly informative cluster size (\cite{kahan2023estimands}) and to protect against bias from using IPTW with GEE (\cite{tchetgen2012specifying}), we  use an independent working correlation structure. Since treatment is assumed to depend on previous covariates and treatments only, $A_{k1}$ depends only on baseline covariates and $A_{k0}$. 
Thus, the stabilized weights equal $1$ also for $A_{k1}$. This implies that for the analysis with stabilized weights, the variance correction term of equation~(\ref{subtr}) only plays a role for treatment $A_{k2}$. 
To improve estimation and also obtain unstabilized weights, we fit the logistic model for the intervention weights using the data at both the 6- and 12-month visit.

We assume that the probabilities of attending booster training $A_{k2}$ depend on the past intervention history, the average past covariates in the cluster and the past covariates of the index person in the cluster. That is, in the intervention arm, that is if $A_{k0}=1$, the cluster-level treatment $A_{k2}$ at time $2$ in the intervention clusters $k$ is predicted by
$g\bigl(\overline{L}_{k1},\overline{A}_{k1}\bigr)=\bigl(\tilde{L}_{k1},L_{k\tilde{i}(k)1},A_{k1}\bigr)$,
where $\tilde{L}_{k1}$ are the average covariates in cluster $k$ at time $1$ and $L_{k\tilde{i}(k)1}$ are the index participant's covariates in cluster $k$ at time $1$. We write out $U_{2k}$ for the estimating equations of the logistic regression used to estimate the exposure weights specifically for HPTN~037. $U_{2k}=0$ for control clusters. Intervention clusters contribute to $U_{2k}$ at visits 6 and 12, where boosters could occur: 
\vspace{-1.1cm}
\begin{equation}
\;\;\;\;\;\;\;\;\;\;\;\;\;\;\;\;\;\;\;\;\;\;\;\;\;\;\;\;\;\;\;\;\;\;\;    U_{2k}
= Z_{k1} (A_{k1}-p_{k1})+ Z_{k2} (A_{k2}-p_{k2}).    
\end{equation} 

The variance estimator is the sandwich estimator of the variance ignoring the estimation of the weights minus the variance correction term of equation~(\ref{subtr}),
with
\begin{equation*}\hat{E}U_{1k}U_{2k}^\top=\frac{1}{K}\sum_{k: \; k \text{ intervention cluster} } U_{1k} U_{2k}^\top.
\end{equation*}
Following equation~(A.8) in Web-appendix~A, for outcomes $Y_{kij}$ in $U_{1k}$, the only terms in $U_{2k}$ that contribute to this product are for $A_{km}$ with $m\in \left\{1,\ldots, j-1\right\}$: thus, for $Y_{ki2}$ the $A_{k1}$ term in $U_{2k}$ contributes, and for $Y_{ki3}$, $Y_{ki4}$, and $Y_{ki5}$, the $A_{k1}$ and the $A_{k2}$ term in $U_{2k}$. 
In addition to the conservative and consistent estimation of the variance, we also performed a clustered bootstrap to obtain 95\% confidence intervals using 1,000 bootstrap samples. 

We estimated the overall effect of the booster sessions among participants who received the initial intervention, and the overall effect of the intervention package components. Booster exposure was modeled as a time-updated variable, and intervention components included the initial intervention and recent receipt of the 6- or 12-month booster. Effects on injection-related behaviors were evaluated longitudinally using multilevel generalized estimating equations, focusing on behaviors such as equipment sharing, front/back loading, and injecting in high-risk settings.  Consistent with recent methodological work on intervention package effects under interference or spillover, these analyses disentangle package intervention effects within networks and over time (\cite{buchanan2024assessing}, \cite{hernandez2024overall}). 

Outcome models adjusted for selected baseline individual- and network-level covariates associated with injection-related risk behavior, while avoiding overparameterization through a prespecified variable selection procedure (\cite{hernandez2024overall}). Covariates included demographic characteristics, substance use behaviors, prior injection risk behaviors, and network-level aggregate measures. When we use stabilized weights, to improve the stability of the weights, the outcome model additionally conditions on the baseline versions of the time-dependent network- and index covariates included in the weight models.
 Weight models incorporated prior intervention history, selected baseline and time-varying covariates, and study visit month. 
Diagnostics indicated no major violations of positivity or model misspecification, with stabilized weights centered near one (Figure~H.1 and Table~H.1). 



\begin{table}[!htp]
\centering
\small
\caption{Estimated rate ratios (RR) for the overall effects of the HPTN 037 peer education interventions on reducing report of any injection risk behavior (per person--visit) during follow-up with 95$\%$ confidence intervals (CI) among participants with at least one follow-up visit$^{1}$}
\vspace{0.05in}
\label{tab:overallHPTN}
\begin{tabular}{l p{3.4cm} p{3.4cm}}
\hline
 & \multicolumn{2}{c}{{\bf Overall}} \\
\hline
 & Initial & Booster \\
\hline
Unadjusted                                              & 0.80 (0.64, 1.01) & 0.58 (0.41, 0.83) \\
Adjusted for baseline covariates$^{2}$                  & 0.84 (0.69, 1.04) & 0.63 (0.45, 0.89) \\
Adjusted for baseline and time-varying& 0.80 (0.67, 0.94) & 0.85 (0.65, 1.11) \\
 covariates$^{2,3}$ \\
IP weighted with conservative variance$^{4,5}$        &   0.85 (0.68, 1.06) &  0.63 (0.44, 0.90) \\
IP weighted with consistent variance$^{4,5}$                              & 0.85 (0.68, 1.05) & 0.63 (0.44, 0.90)\\
IP weighted with bootstrap CI$^{5,6}$                              & 0.85 (0.68, 1.04) & 0.63 (0.43, 0.89)\\
\hline
\end{tabular}\\
\raggedright
$^1$ Analysis included a total of 560 participants and 1,598 person-visits with 509 events total. One participant was excluded due to missing baseline information on spending the night on the street (in the past 6 months) and spending time in jail (in the past 6 months) at baseline. The intervention consisted of initial only and recent exposure for the 6- or 12-month booster in addition to the initial intervention. \\
$^2$ Baseline covariates included individual-level Hispanic (yes vs. no), report of any injection risk behavior (yes vs. no), injected daily in the last month (yes vs. no), and alcohol use (got drunk vs. no), index member race (nonwhite vs. white), and network-level prevalence of report of any injection risk behavior.\\
$^3$ Adjusted for the same individual-level covariates included in the baseline model with their time-varying analog (if applicable), network-level prevalence of report of any injection risk behavior at baseline, index member race, index self-report of injection risk behavior at prior visit, and prevalence of injection risk behavior at the prior visit in the network.\\
$^4$ Finite sample variance used $K/(K-d-p-q)$ for conservative variance and $(K-d-p-q)^2/K^2$ for correction term. Estimated standard error for initial is 0.1106 with conservative variance and 0.1104 with consistent variance. Estimated standard error for booster is 0.1825 with conservative variance and 0.1824 with consistent variance.\\
$^5$ Inverse probability weighted (IP weighted) with stabilized weights. Exposure weight model fit with standard logistic regression and adjusted for index injection risk behavior at prior visit, index race, network prevalence of injection risk behavior at baseline and at prior visit. Outcome model included individual-level variables at baseline: report of any injection risk behavior, Hispanic, alcohol use, and injected daily in the last month, and for stabilization, index race and network-level average of report of injection risk behavior at baseline.\\
$^6$ 95\% percentile bootstrap CI: 2.5th and 97.5th percentiles of the risk ratio across 984 converged bootstrap samples (of 1000; 98.4\% convergence), resampling networks (clusters) within randomization arm and re-estimating the weights in each sample.
\end{table}

651 of 696 participants reported injection drug use at baseline, and 560 contributed at least one follow-up visit, resulting in 1,598 person-visits. The estimated overall effect of the initial peer education intervention was protective, corresponding to a 12\% reduction in the rate of injection-related risk behavior (RR = 0.85; 95\% CI: 0.68, 1.05). Confidence intervals (Table~\ref{tab:overallHPTN}) were similar across variance estimation approaches.
Recent exposure to the 6- or 12-month booster, in combination with the initial intervention, was associated with a 37\% reduction in the overall rate of reported injection-related risk behavior compared with assignment to the control condition (RR = 0.63; 95\% CI: 0.44, 0.90).

\section{Discussion}






Marginal Structural Models (MSMs) are among the most-applied causal inference methods in medicine and public health. Current applications often run the bootstrap to calculate confidence intervals, which can take considerable computing time especially for large datasets, which are increasingly common. We provide conservative as well as consistent estimators of the variance for MSMs which take negligible computing time. The widespread adoption of MSMs in statistical practice underscores the importance of developing methods that reduce the computational cost of fitting these models.

We show that Inverse Probability of Treatment Weighting (IPTW) of MSMs, also for cluster-level interventions where the intervention depends on previous outcomes and treat-ment- and covariate histories of all participants in a cluster, lead to consistent, asymptotically normal estimators as the number of clusters gets large, if a working identity correlation matrix is used to construct the estimating equations. Variance estimation for the resulting MSM parameter estimates is complicated since the IPTW weights are estimated in a first step. We show that the sandwich estimator of the variance ignoring estimation of the weights leads to conservative inference, with the resulting 95\% confidence intervals asymptotically having 95\% coverage or more. We provide a correction term to obtain a consistent estimator of the variance, leading to confidence intervals with asymptotically 95\% coverage.

The simulations show that for the parameters most affected by the IPTW, there can be substantial improvements from implementing the consistent estimator of the variance, with sample sizes needed to obtain a specific precision substantially smaller when the consistent estimator of the variance is used. For parameters not as much affected by the weighting, correcting the conservative variance estimator to obtain a consistent variance does not make a substantial difference. Whether it is worth using the consistent estimator of the variance will depend on the application. A rule of thumb is to use the consistent estimator of the variance if the conservative estimator of the variance leads to confidence intervals with sub-par width. The simulations also show that even with a somewhat large number of clusters, finite-sample corrections to the consistent estimator of the variance are important to obtain acceptable coverage. This could be due to the estimated subtracted correction term always being positive definite, even when nothing should be subtracted.


For a small number of clusters, the bootstrap could be used, resampling the clusters. If the cluster sizes are too large to run the bootstrap directly, a pre-processing step could first calculate the average outcome in each cluster, and weight the cluster averages by the corresponding cluster size. With the main disadvantage of the bootstrap being its running time, avoiding the bootstrap is more important with a large number of clusters.

In the HIV application of Section~\ref{Application}, not adjusting and adjusting for baseline and time-dependent covariates leads to different results than IPTW of MSMs, so MSMs are needed. There is no substantial gain from using the consistent estimator of the variance compared to the conservative sandwich estimator of the variance that ignores estimation of the weights, likely due to weak time-varying confounding. However, the bootstrap could be avoided by calculating the consistent estimator of the variance. 

If the cluster size is informative, one can choose to include the cluster size in the MSM. The theory in this article remains valid, provided that the MSM is correctly specified including its dependence on cluster size. 

Our results do not apply when interest lies in the treatment effect on the treated, or on the effect of so-called modified treatment regimes. For example, \cite{reifeis2022variance} 
provide a consistent estimator for the treatment effect on the treated, and recent works 
estimate the effect of interventions that modify the received treatment. Their estimands depend on the distribution of the actual treatments, so their $\eta$ is not only a nuisance parameter but also defines the estimand. In such settings, the sandwich estimator of the variance ignoring estimation of $\eta$ may not be conservative.

In conclusion, there are many settings where it is fine to ignore estimation of the weights: the conservative estimator of the variance is conservative and may not lead to a substantial overestimation of the variance. However, our simulations show that there are settings where if the consistent estimator of the variance is used instead, a substantially smaller sample size suffices to estimate the MSM parameters with the same precision. Our theory and simulations also show that such efficiency gain can especially be expected if the treatment initiation model includes substantial time-dependent predictors of the outcomes.

\vspace*{-14pt} 
\section*{Acknowledgements and Funding}

We are very grateful to the participants in HPTN 037 for their participation in the study.
This work was funded by NSF DMS 1854934 to Judith J.~Lok, R01 MH134715 to Ashley Buchanan, and NIH/NIEHS DP1 ES025459 to Donna Spiegelman. 
\vspace*{-14pt} 

\section*{Software and Data Availability}

SAS 9.4 (SAS Institute Inc., Cary, North Carolina, USA) was
used for all simulations. R was used for the data application. SAS and R lead to the exact same conservative and the exact same consistent estimates of the variance for the first simulated dataset. Flexible R code can be found on Donna Spiegelman's website. 

The HIV Prevention Trials Network HPTN~037 data supporting our
findings are publicly available and can be requested from the Statistical Center for HIV/AIDS Research and Prevention through the ATLAS Science Portal through \url{https://atlas.scharp.org/cpas}. 

\vspace*{-14pt} 
\addcontentsline{toc}{chapter}{Bibliography}
\bibliographystyle{biom} \bibliography{ref}
\end{document}


\maketitle 


\appendix

\renewcommand{\thetable}{\thesection.\arabic{table}}
\renewcommand{\thefigure}{\thesection.\arabic{figure}}
\renewcommand{\theequation}{\thesection.\arabic{equation}}

\counterwithin{table}{section}
\counterwithin{figure}{section}
\counterwithin{equation}{section}

\section{Proofs}\label{proofs}

\begin{thm} \label{MSMest}The estimating equations $U_{1k}$ in equation~(\ref{U1}) are unbiased estimating equations under Marginal Structural Model~\ref{MSM}, Assumption of No Unmeasured Confounding~\ref{nuc}, Positivity Assumption~\ref{pos}, and Consistency Assumption~\ref{consistency}.
\end{thm}

\noindent {\bf Proof:} We consider each summand separately. This proof of is similar to e.g.\ \cite{Rotnetal2007} and \cite{Michaelsafe}, censoring clusters once they go off treatment strategy $\overline{a}_{j-1}$; such censoring is Missing At Random because of the Assumption of No Unmeasured Confounding~\ref{nuc}. First, we show that under Marginal Structural Model~\ref{MSM} and Consistency Assumption~\ref{consistency} and if we are not dividing by zero (we get back to that below), for any $h(X_{ki},\overline{a}_{j-1})$ (including $h(X_{ki},\overline{a}_{j-1})$ that depends on $\beta$),
\begin{equation}\label{EE1}
E\left(\frac{1_{\overline{A}_{kj-1}=\overline{a}_{j-1}}}{P\bigl(\overline{A}_{kj-1}=\overline{a}_{j-1}|\overline{L}^{(\overline{a}_{j-1})}_{kj}\bigr)} h(X_{ki},\overline{a}_{j-1})  (Y_{kij}-\mu_{kij}(X_{ki},\overline{a}_{j-1};\beta))\right)=0.
\end{equation}
If we are not dividing by zero, this follows since
\begin{eqnarray*}
\lefteqn{E\left(\frac{1_{\overline{A}_{kj-1}=\overline{a}_{j-1}}}{P\bigl(\overline{A}_{kj-1}=\overline{a}_{j-1}|\overline{L}^{(\overline{a}_{j-1})}_{kj}\bigr)} h(X_{ki},\overline{a}_{j-1})  (Y_{kij}-\mu_{kij}(X_{ki},\overline{a}_{j-1};\beta))\right)}\\
&=&E\left(\frac{1_{\overline{A}_{kj-1}=\overline{a}_{j-1}}}{P\bigl(\overline{A}_{kj-1}=\overline{a}_{j-1}|\overline{L}^{(\overline{a}_{j-1})}_{kj}\bigr)} h(X_{ki},\overline{a}_{j-1})  (Y^{(\overline{a}_{j-1})}_{kij}-\mu_{kij}(X_{ki},\overline{a}_{j-1};\beta))\right)\\
&=&E\left(E\left[\frac{1_{\overline{A}_{kj-1}=\overline{a}_{j-1}}}{P\bigl(\overline{A}_{kj-1}=\overline{a}_{j-1}|\overline{L}^{(\overline{a}_{j-1})}_{kj}\bigr)} h(X_{ki},\overline{a}_{j-1})  (Y^{(\overline{a}_{j-1})}_{kij}-\mu_{kij}(X_{ki},\overline{a}_{j-1};\beta))\mid\overline{L}^{(\overline{a}_{j-1})}_{kj}\right]\right)\\
&=&E\left(\frac{h(X_{ki},\overline{a}_{j-1})  (Y^{(\overline{a}_{j-1})}_{kij}-\mu_{kij}(X_{ki},\overline{a}_{j-1};\beta))}{P\bigl(\overline{A}_{kj-1}=\overline{a}_{j-1}|\overline{L}^{(\overline{a}_{j-1})}_{kj}\bigr)}E\left[1_{\overline{A}_{kj-1}=\overline{a}_{j-1}}|\overline{L}^{(\overline{a}_{j-1})}_{kj}\right]\right)\\
&=&E\left(\frac{h(X_{ki},\overline{a}_{j-1})  (Y^{(\overline{a}_{j-1})}_{kij}-\mu_{kij}(X_{ki},\overline{a}_{j-1};\beta))}{P\bigl(\overline{A}_{kj-1}=\overline{a}_{j-1}|\overline{L}^{(\overline{a}_{j-1})}_{kj}\bigr)}P\bigl(\overline{A}_{kj-1}=\overline{a}_{j-1}|\overline{L}^{(\overline{a}_{j-1})}_{kj}\bigr)\right)\\
&=&E\left(h(X_{ki},\overline{a}_{j-1})  (Y^{(\overline{a}_{j-1})}_{kij}-\mu_{kij}(X_{ki},\overline{a}_{j-1};\beta))\right)\\
&=&E\left(E\left[h(X_{ki},\overline{a}_{j-1})  (Y^{(\overline{a}_{j-1})}_{kij}-\mu_{kij}(X_{ki},\overline{a}_{j-1};\beta))|X_{ki}\right]\right)
=0,
\end{eqnarray*}
where the first equality uses Consistency Assumption~\ref{consistency}, the second equality uses the Law of Iterated Expectations, the third equality uses that $Y^{(\overline{a}_{j-1})}_{kij}$ and $X_{ki}$ are included in $\overline{L}^{(\overline{a}_{j-1})}_{kj}$ (and so are fixed in that conditional expectation and can come out), and the last equality uses Marginal Structural Model Assumption~\ref{MSM}.

Next, we show that under No Unmeasured Confounding Assumption~\ref{nuc} and Consistency Assumption~\ref{consistency}, for $(\overline{L}_{km},\overline{A}_{km-1})$ for which $\overline{A}_{kj-1}=\overline{a}_{j-1}$,
\begin{equation}\label{EE2}
P\bigl(\overline{A}_{kj-1}=\overline{a}_{j-1}|\overline{L}^{(\overline{a}_{j-1})}_{kj}\bigr)=\prod_{m=0}^{j-1}P\bigl(A_{km}=a_{m}|\overline{L}_{km},\overline{A}_{km-1}=\overline{a}_{m-1}\bigr).
\end{equation}
This follows since
\begin{eqnarray*}
P\bigl(\overline{A}_{kj-1}=\overline{a}_{j-1}|\overline{L}^{(\overline{a}_{j-1})}_{kj}\bigr)
&=&\prod_{m=0}^{j-1}P\bigl(A_{km}=a_{m}|\overline{L}^{(\overline{a}_{j-1})}_{kj},\overline{A}_{km-1}=\overline{a}_{m-1}\bigr)\\
&=&\prod_{m=0}^{j-1}P\bigl(A_{km}=a_{m}|\overline{L}^{(\overline{a}_{j-1})}_{kj},\overline{L}_{km},\overline{A}_{km-1}=\overline{a}_{m-1}\bigr)\\
&=&\prod_{m=0}^{j-1}P\bigl(A_{km}=a_{m}|\overline{L}_{km},\overline{A}_{km-1}=\overline{a}_{m-1}\bigr),
\end{eqnarray*}
where the second equality uses Consistency Assumption~\ref{consistency} which implies that on $\overline{A}_{km-1}=\overline{a}_{m-1}$, $\overline{L}_{km}=\overline{L}^{(\overline{a}_{m-1})}_{km}$ which is already conditioned on through $\overline{L}^{(\overline{a}_{j-1})}_{kj}$, and the last equality uses Assumption of No Unmeasured Confounding~\ref{nuc}. 

Equation~(\ref{EE2}) and Positivity Assumption~\ref{pos} imply that we are not dividing by zero in equation~(\ref{EE1}).
Hence, combining equations~(\ref{EE1}) and (\ref{EE2}) implies that the estimating equations $U_{1k}$ in equation~(\ref{U1}) indeed have expectation zero. 
\hfill $\Box$\medskip

\begin{thm} \label{Donsker}Suppose that $(\tilde{\beta},\tilde{\eta})$ is consistent. Then equation~(\ref{derivative1}),
\begin{equation*}
\left.\frac{\partial}{\partial(\beta,\eta)}\right|_{(\tilde{\beta},\tilde{\eta})}P_K\left(\begin{array}{c} U_{1k}(\beta,\eta)\\U_{2k}(\eta)\end{array}\right)
\rightarrow^P E\left(\left.\frac{\partial}{\partial(\beta,\eta)}\right|_{{(\beta^*,\eta^*})}\left(\begin{array}{c} U_{1k}(\beta,\eta)\\U_{2k}(\eta)\end{array}\right)\right),
\end{equation*}
holds under Marginal Structural Model Assumption~\ref{MSM} and Assumption~\ref{prop}.
\end{thm}

\noindent {\bf Proof:} Under Assumptions~\ref{MSM} and~\ref{prop}, $\partial/\partial(\beta,\eta) (U_{1k},U_{2k})$ form a Donsker class by Example~19.7 in \cite{Vaart}, so that
\begin{equation*}
\sup_{(\beta,\eta)}\left\|\frac{\partial}{\partial(\beta,\eta)} P_K\left(\begin{array}{c} U_{1k}(\beta,\eta)\\U_{2k}(\eta)\end{array}\right) - E\left(\frac{\partial}{\partial(\beta,\eta)}\left(\begin{array}{c} U_{1k}(\beta,\eta)\\U_{2k}(\eta)\end{array}\right)\right)\right\|\rightarrow^P 0.
\end{equation*}
Moreover, since $\partial/\partial(\beta,\eta) (U_{1k},U_{2k})$ is continuous in $(\beta,\eta)$ and bounded because of Assumptions~\ref{MSM} and~\ref{prop}, Lebesgue's Dominated Convergence Theorem implies that 
\begin{equation*}
\left. E\left(\frac{\partial}{\partial(\beta,\eta)}\left(\begin{array}{c} U_{1k}(\beta,\eta)\\U_{2k}(\eta)\end{array}\right)\right)\right|_{(\tilde{\beta},\tilde{\eta})}
\stackrel{P}{\rightarrow} \left.E\left(\frac{\partial}{\partial(\beta,\eta)}\left(\begin{array}{c} U_{1k}(\beta,\eta)\\U_{2k}(\eta)\end{array}\right)\right)\right|_{(\beta^*,\eta^*)}.
\end{equation*}
Combining, using the triangle inequality, it follows that indeed equation~(\ref{derivative1}) holds.
\hfill $\Box$

\begin{thm} \label{projident} Under Marginal Structural Model~\ref{MSM} and Assumption~\ref{prop}, equation~(\ref{U1der-g}) holds:
\begin{equation*}
E\frac{\partial}{\partial \eta}U_{1k}(\beta,\eta)=-E\left(U_{1k}U_{2k}^\top\right).
\end{equation*}
\end{thm}

\noindent {\bf Proof:} First, we focus on the left hand side of equation~(\ref{U1der-g}), then on the right hand side of equation~(\ref{U1der-g}).

Recall the parameterization from Assumption~\ref{prop}.
First,
\begin{eqnarray*}
\frac{\partial}{\partial \eta}\frac{1}{P(A_{kj}=1|\overline{L}_{kj},\overline{A}_{kj-1})}
&=&\frac{\partial}{\partial \eta}(1+\exp(-\eta g(\overline{L}_{kj},\overline{A}_{kj-1}))\\
&=&- \exp(-\eta g(\overline{L}_{kj},\overline{A}_{kj-1})) g(\overline{L}_{kj},\overline{A}_{kj-1})\\
&=&-\frac{P(A_{kj}=0|\overline{L}_{kj},\overline{A}_{kj-1})}{P(A_{kj}=1|\overline{L}_{kj},\overline{A}_{kj-1})} g(\overline{L}_{kj},\overline{A}_{kj-1})\\
&=&\frac{P(A_{kj}=1|\overline{L}_{kj},\overline{A}_{kj-1})-1}{P(A_{kj}|\overline{L}_{kj},\overline{A}_{kj-1})} g(\overline{L}_{kj},\overline{A}_{kj-1}),
\end{eqnarray*}
on the event $A_{kj}=1$, where the third equality follows since $P(A=0)/P(A=1)$, with the appropriate conditioning events, equals
$exp(-\eta g(\overline{L}_{kj},\overline{A}_{kj-1}))$.
Second,
\begin{eqnarray*}
\frac{\partial}{\partial \eta}\frac{1}{P(A_{kj}=0|\overline{L}_{kj},\overline{A}_{kj-1})}
&=&\frac{\partial}{\partial \eta}(1+\exp(\eta g(\overline{L}_{kj},\overline{A}_{kj-1})))\\
&=&\exp(\eta g(\overline{L}_{kj},\overline{A}_{kj-1}))g(\overline{L}_{kj},\overline{A}_{kj-1})\\
&=&\frac{P(A_{kj}=1|\overline{L}_{kj},\overline{A}_{kj-1})}{P(A_{kj}=0|\overline{L}_{kj},\overline{A}_{kj-1})} g(\overline{L}_{kj},\overline{A}_{kj-1})\\
&=&\frac{P(A_{kj}=1|\overline{L}_{kj},\overline{A}_{kj-1})}{P(A_{kj}|\overline{L}_{kj},\overline{A}_{kj-1})} g(\overline{L}_{kj},\overline{A}_{kj-1})
\end{eqnarray*}
on the event $A_{kj}=0$. Combining, it follows that
\begin{equation}\label{derPA-g}
\frac{\partial}{\partial \eta}\frac{1}{P(A_{kj}|\overline{L}_{kj},\overline{A}_{kj-1})}
=g(\overline{L}_{kj},\overline{A}_{kj-1})\frac{P(A_{kj}=1|\overline{L}_{kj},\overline{A}_{kj-1})-A_{kj}}{P(A_{kj}|\overline{L}_{kj},\overline{A}_{kj-1})}.
\end{equation}

For $j\geq 1$, let
\begin{equation}
Q_{kij}(\overline{a}_{j-1};\beta)=\left(\prod_{m=0}^{j-1} P(A_{km}=a_{m}|X_{k},A_{km-1}=a_{m-1};\xi)\right)
\left(\frac{\partial}{\partial \beta} \mu_{kij}\right)^\top \frac{(Y_{kij}-\mu_{kij}(X_{ki};\beta))}{V\bigl(X_{ki},\overline{a}_{j-1};\beta\bigr)},
\end{equation}
where $\partial/\partial \beta \,\mu_{kij}=\partial/\partial \beta \,\mu_{kij}(X_{ki},\overline{a}_{j-1};\beta)$.
Then
\begin{equation}
U_{1k}(\beta,\eta)=\sum_{i=1}^{n_k} \sum_{j=1}^J\sum_{\overline{a}_{j-1}} 
\frac{1_{\overline{A}_{kj-1}=\overline{a}_{j-1}}}{\prod_{m=0}^{j-1} P(A_{km}=a_{m}|\overline{L}_{km},A_{km-1}=a_{m-1};\eta)}Q_{kij}(\overline{a}_{j-1};\beta).
\end{equation}
Combining with equation~(\ref{derPA-g}), the contribution of participant $i$ in cluster $k$ at time $j$ to $E\frac{\partial}{\partial \eta}U_{1k}(\beta,\eta)$ equals
\begin{equation*}
E\left(Q_{kij}(\overline{A}_{j-1};\beta)\frac{1}{\prod_{m=0}^{j-1} P(A_{km}=a_{m}|\overline{L}_{km},A_{km-1}=a_{m-1};\eta)} \sum_{m=0}^{j-1} g(\overline{L}_{km},\overline{A}_{km-1})
\left(p_{km}(\eta)-A_{km}\right)\right).
\end{equation*}
Thus, with $i$ indexing participants, $k$ indexing clusters, and $j$, $m$ indexing time points,
\begin{eqnarray}\label{g-U1der}
\lefteqn{E\frac{\partial}{\partial \eta}U_{1k}(\beta,\eta)=\sum_{i=1}^{n_k}\sum_{j=1}^J\sum_{\overline{a}_{j-1}}\sum_{m=0}^{j-1}  }\\
&&E\left(Q_{kij}(\overline{a}_{j-1};\beta)\frac{1_{\overline{A}_{kj-1}=\overline{a}_{j-1}}}{\prod_{\tilde{j}=0}^{j-1} P(A_{k\tilde{j}}=a_{\tilde{j}}|\overline{L}_{k\tilde{j}},A_{k\tilde{j}-1}=a_{\tilde{j}-1};\eta)} g(\overline{L}_{km},\overline{A}_{km-1})
\left(p_{km}(\eta)-A_{km}\right)\right).\nonumber
\end{eqnarray}

Next consider 
\begin{eqnarray}\label{U1U2}
\lefteqn{E(U_{1k}U_{2k}^\top)=\sum_{i=1}^{n_k}\sum_{j=1}^J  }\\
&&E\left(Q_{kij}(\overline{A}_{kj-1};\beta)\frac{1}{\prod_{\tilde{j}=0}^{j-1} P(A_{k\tilde{j}}=A_{k\tilde{j}}|L_{k\tilde{j}},A_{k\tilde{j}-1};\eta)} \sum_{m=0}^{J-1} g(\overline{L}_{km},\overline{A}_{km-1})(A_{km}-p_{km}(\eta))\right),\nonumber
\end{eqnarray}
with a slight abuse of notation: $P(A_{k\tilde{j}}=A_{k\tilde{j}}|L_{k\tilde{j}},A_{k\tilde{j}-1};\eta)$ is the conditional probability of cluster $k$ receiving the treatment they are actually receiving.
For $m\geq j$, 
\begin{eqnarray}\lefteqn{E\left[Q_{kij}(\overline{A}_{kj-1};\beta)\frac{1}{\prod_{\tilde{j}=0}^{j-1} P(A_{k\tilde{j}}=A_{k\tilde{j}}|\overline{L}_{k\tilde{j}},A_{k\tilde{j}-1};\eta)} g(\overline{L}_{km},\overline{A}_{km-1})(A_{km}-p_{km}(\eta))\mid \overline{L}_{km},A_{km-1}\right]}\nonumber\\
&=&Q_{kij}(\overline{A}_{j-1})\frac{1}{\prod_{\tilde{j}=0}^{j-1} P(A_{k\tilde{j}}=A_{\tilde{j}}|\overline{L}_{k\tilde{j}},A_{k\tilde{j}-1};\eta)} g(\overline{L}_{km},\overline{A}_{km-1}) E\left[(A_{km}-p_{km}(\eta))\mid \overline{L}_{km},A_{km-1}\right]\nonumber\\
&=&0,\label{mgeqj0}
\end{eqnarray}
where the first equality holds because $Y_{kij}$ is included in $L_{kim}$. Thus, terms with $m\geq j$ in equation~(\ref{U1U2}) are equal to 0. Similar conditioning does not work for $m< j$ since it would not fix $Y_{kij}$, whereas conditioning on $(\overline{L}_{kj}, \overline{A}_{kj-1})$ would fix $A_{km}$. Combining with equation~(\ref{g-U1der}) for $E\frac{\partial}{\partial \eta}U_{1k}(\beta,\eta)$, equation~(\ref{U1der-g}) follows.
\hfill $\Box$

\begin{thm}\label{U2PL}
Under Assumption~\ref{prop},
\begin{equation}\label{pFisherinfo-g}
E\frac{\partial}{\partial \eta}U_{2k}(\eta)=-E\left(U_{2k}^{\otimes 2}\right).
\end{equation}
\end{thm}

\noindent {\bf Proof:} This follows from a partial Fisher information argument. It can also be seen directly as follows.
\begin{equation*}
U_{2k}(\eta)=\sum_{j=0}^{J-1}g(\overline{L}_{kj},\overline{A}_{kj-1}) (A_{kj}-p_{kj}).
\end{equation*}
Thus,
\begin{eqnarray*}
E\left(U_{2k}^{\otimes 2}\right)&=&E\left(\sum_{j}\sum_{m}g(\overline{L}_{kj},\overline{A}_{kj-1})g(\overline{L}_{km},\overline{A}_{km-1}) (A_{kj}-p_{kj})(A_{km}-p_{km})\right)\\
&=&E\left(\sum_{j}g(\overline{L}_{kj},\overline{A}_{kj-1})^{\otimes 2} (A_{kj}-p_{kj})^2\right)\\
&=&E\left(\sum_{j}g(\overline{L}_{kj},\overline{A}_{kj-1})^{\otimes 2} (A_{kj}+p_{kj}^2-2A_{kj}p_{kj})\right)\\
&=&E\left(\sum_{j}g(\overline{L}_{kj},\overline{A}_{kj-1})^{\otimes 2} (p_{kj}+p_{kj}^2-2p_{kj}^2)\right)\\
&=&E\left(\sum_{j}g(\overline{L}_{kj},\overline{A}_{kj-1})^{\otimes 2} p_{kj}(1-p_{kj})\right),
\end{eqnarray*}
where for the second equality, for $m<j$, conditioning on $(\overline{L}_{kj},\overline{A}_{kj-1})$ shows that the term is $0$, and for $j<m$, conditioning on $(\overline{L}_{km},\overline{A}_{km-1})$ shows that the term is $0$. The fourth equality uses conditioning on $(\overline{L}_{kj},\overline{A}_{kj-1})$. Moreover,
\begin{eqnarray*}
E\frac{\partial}{\partial \eta} U_{2k}
&=&E\Bigl(\frac{\partial}{\partial \eta} \sum_{j}g(\overline{L}_{kj},\overline{A}_{kj-1}) (A_{kj}-p_{kj})\Bigr)\\
&=&-E\Bigl( \sum_{j}g(\overline{L}_{kj},\overline{A}_{kj-1}) \frac{\partial}{\partial \eta} p_{kj}\Bigr)\\
&=&-E\Bigl( \sum_{j}g(\overline{L}_{kj},\overline{A}_{kj-1})^{\otimes 2} p_{kj} (1-p_{kj})\Bigr)
,
\end{eqnarray*}
since 
\begin{equation*}
\frac{\partial}{\partial \eta} p_{kj}=g(\overline{L}_{kj},\overline{A}_{kj-1})^\top p_{kj} (1-p_{kj}).
\end{equation*}
Thus, indeed, $E\frac{\partial}{\partial \eta} U_{2k}=-E\left(U_{2k}^{\otimes 2}\right)$, that is, equation~(\ref{pFisherinfo-g}) holds.
\hfill $\Box$

\begin{thm}\label{VAR}
The asymptotic variance of $\hat{\beta}$ equals the expression in equation~(\ref{g-asvar}):
\begin{equation*}
\left(E\frac{\partial}{\partial \beta}U_{1k}(\beta,\eta)\right)^{-1}\left(EU_{1k}^{\otimes 2}
-E\left(U_{1k}U_{2k}^\top\right)
\left(EU_{2k}^{\otimes 2}\right)^{-1}\left(EU_{1k}U_{2k}^\top\right)^\top\right)\left(E\frac{\partial}{\partial \beta}U_{1k}(\beta,\eta)\right)^{-1\,\top}.
\end{equation*}
\end{thm}

\noindent {\bf Proof:} To calculate the limiting variance, notice that
\begin{eqnarray*}
\lefteqn{E\left(\left(-U_{1k}+E(U_{1k}U_{2k}^\top)
\left(EU_{2k}^{\otimes 2}\right)^{-1}U_{2k}\right)\left(-U_{1k}+E(U_{1k}U_{2k}^\top)
\left(EU_{2k}^{\otimes 2}\right)^{-1}U_{2k}\right)^\top\right)}\\
&=&EU_{1k}^{\otimes 2}
-E\left(U_{1k}U_{2k}^\top\right)
\left(EU_{2k}^{\otimes 2}\right)^{-1}\left(EU_{1k}U_{2k}^\top\right)^\top\\
&&-E\left(U_{1k}U_{2k}^\top\right)\left(EU_{2k}^{\otimes 2}\right)^{-1}(E(U_{1k}U_{2k}^\top))^\top
+E\left(U_{1k}U_{2k}^\top\right) \left(EU_{2k}^{\otimes 2}\right)^{-1}\left(EU_{2k}^{\otimes 2}\right)\left(EU_{2k}^{\otimes 2}\right)^{-1}\left(EU_{1k}U_{2k}^\top\right)^\top\\
&=&EU_{1k}^{\otimes 2}
-2E\left(U_{1k}U_{2k}^\top\right)
\left(EU_{2k}^{\otimes 2}\right)^{-1}\left(E\left(U_{1k}U_{2k}^\top\right)\right)^\top+E\left(U_{1k}U_{2k}^\top\right)\left(EU_{2k}^{\otimes 2}\right)^{-1}\left(EU_{1k}U_{2k}^\top\right)^\top\\
&=&EU_{1k}^{\otimes 2}
-E\left(U_{1k}U_{2k}^\top\right)
\left(EU_{2k}^{\otimes 2}\right)^{-1}\left(EU_{1k}U_{2k}^\top\right)^\top.
\end{eqnarray*}
Combining with equation~(\ref{g-asdsn}), it follows that the asymptotic variance of $\hat{\beta}$ equals the expression in equation~(\ref{g-asvar}).
\hfill $\Box$

\begin{thm}\label{proj}
Ignoring estimation of the weights leads to conservative inference when the sandwich estimator of the variance is used.
\end{thm}

\noindent {\bf Proof:} We show this by direct calculation in the main text. Here we show it also follows from a projection argument. As in \cite{RR95} for Inverse Probability of Censoring Weighting, $-U_{1k}+\left(EU_{1k}U_{2k}^\top\right) \left(EU_{2k}^{\otimes 2}\right)^{-1}U_{2k}$ in equation~(\ref{g-asdsn}) is the projection of $-U_{1k}$ onto the orthocomplement of $U_{2k}$. This follows because first, $\left(EU_{1k}U_{2k}^\top\right) \left(EU_{2k}^{\otimes 2}\right)^{-1}U_{2k}$ is a linear combination of $U_{2k}$, and second, 
\begin{equation*}
-U_{1k}+\left(EU_{1k}U_{2k}^\top\right) \left(EU_{2k}^{\otimes 2}\right)^{-1}U_{2k}
\end{equation*}
is orthogonal to $U_{2k}$:
\begin{eqnarray*}\lefteqn{E\left(\left(-U_{1k}+\left(EU_{1k}U_{2k}^\top\right) \left(EU_{2k}^{\otimes 2}\right)^{-1}U_{2k}\right)U_{2k}^\top\right)\hspace{2cm}\;}\\
&=&-\left(EU_{1k}U_{2k}^\top\right)+\left(EU_{1k}U_{2k}^\top\right) \left(EU_{2k}^{\otimes 2}\right)^{-1}\left(EU_{2k}^{\otimes 2}\right)=0.
\end{eqnarray*}
\hfill $\Box$

\begin{thm}\label{VAReta} An estimate of $E\left(U_{2k}^{\otimes 2}\right)$ can be obtained from standard software by
\begin{equation*}
\hat{E}\left(U_{2k}^{\otimes 2}\right)=(\widehat{{\rm ASVAR}}(\hat{\eta}))^{-1}=(\widehat{{\rm VAR}}(\hat{\eta}) K)^{-1},
\end{equation*}
with $\widehat{{\rm VAR}}(\hat{\eta})$ provided by the standard software used to estimate $\eta$. 
\end{thm}

\noindent {\bf Proof:} This follows from classical theory on the partial Fisher information. In the interest of a self-contained exposition, it is written out here for this particular case. A Taylor expansion leads to
\begin{equation*}
0=P_K U_{2k}(\hat{\eta})
=P_KU_{2k}(\eta^*)+\left(\left.\frac{\partial}{\partial \eta}\right|_{\tilde{\eta}} P_K U_{2k}(\eta)\right)\left(\hat{\eta}-\eta^*\right)
\end{equation*}
with $\tilde{\eta}$ between $\hat{\eta}$ and $\eta^*$, possibly different in each row. Hence
\begin{equation*}
\sqrt{K}\left(\hat{\eta}-\eta^*\right)=-\left(\left.\frac{\partial}{\partial \eta}\right|_{\tilde{\eta}} P_K U_{2k}(\eta)\right)^{-1}
\sqrt{K}P_KU_{2k}(\eta^*).
\end{equation*}
Since $\hat{\eta}$ is consistent, the first factor
\begin{equation*}
\left(\left.\frac{\partial}{\partial \eta}\right|_{\tilde{\eta}} P_K U_{2k}(\eta)\right)\xrightarrow{P} E\left(\left.\frac{\partial}{\partial \eta}\right|_{\eta^*} U_{2k}(\eta)\right).
\end{equation*}
The Central Limit Theorem can be applied to $\sqrt{K}P_KU_{2k}(\eta^*)$. Combining, it follows that
\begin{equation*}
\sqrt{K}\left(\hat{\eta}-\eta^*\right)\xrightarrow{\cal D} -\left(E\left(\left.\frac{\partial}{\partial \eta}\right|_{\eta^*} U_{2k}(\eta)\right)\right)^{-1}
{\cal N}\left(0,\left(EU_{2k}^{\otimes 2} (\eta^*)\right)\right).
\end{equation*}
Combining with equation~({\ref{pFisherinfo-g}), it follows that
\begin{equation*}
\sqrt{K}\left(\hat{\eta}-\eta^*\right)\xrightarrow{\cal D} {\cal N}\left(0,
\left(EU_{2k}^{\otimes 2} (\eta^*)\right)^{-1}\right).
\end{equation*}
\hfill $\Box$

Estimating the variance is facilitated by
\begin{thm}\label{Eddbeta} Under Marginal Structural Model Assumption~\ref{MSM},
\begin{equation*}E\frac{\partial}{\partial \beta}U_{1k}(\beta,\eta)=-\sum_{i=1}^{n_k}\sum_{j=1}^J
E\left(w_{kj}\left(\frac{\partial}{\partial \beta} \mu_{kij}(X_{ki},\overline{A}_{kj-1};\beta)\right)^\top \frac{\frac{\partial}{\partial \beta}\mu_{kij}(X_{ki},\overline{A}_{kj-1};\beta)}{V\bigl(X_{ki},\overline{a}_{j-1};\beta\bigr)}\right).
\end{equation*}
\end{thm}

\noindent {\bf Proof:} 
\begin{eqnarray*}
\lefteqn{E\frac{\partial}{\partial \beta}U_{1k}(\beta,\eta)}\\
&=&\sum_{i=1}^{n_k}\sum_{j=1}^J
E\frac{\partial}{\partial \beta}\left(\left(\frac{\partial}{\partial \beta} \mu_{kij}(X_{ki},\overline{A}_{kj-1};\beta)\right)^\top w_{kj}\frac{(Y_{kij}-\mu_{kij}(X_{ki},\overline{A}_{kj-1};\beta))}{V\bigl(X_{ki},\overline{a}_{j-1};\beta\bigr)}\right)\nonumber\\
&=&\sum_{i=1}^{n_k}\sum_{j=1}^J
E\left(\frac{\partial}{\partial \beta}\left(\left(\frac{\partial}{\partial \beta} \mu_{kij}(X_{ki},\overline{A}_{kj-1};\beta)\right)^\top\right) w_{kj}\frac{(Y_{kij}-\mu_{kij}(X_{ki},\overline{A}_{kj-1};\beta))}{V\bigl(X_{ki},\overline{a}_{j-1};\beta\bigr)}\right)\nonumber\\
&&-\sum_{i=1}^{n_k}\sum_{j=1}^J
E\left(w_{kj}\left(\frac{\partial}{\partial \beta} \mu_{kij}(X_{ki},\overline{A}_{kj-1};\beta)\right)^\top \frac{\partial}{\partial \beta}\mu_{kij}(X_{ki},\overline{A}_{kj-1};\beta)/V\bigl(X_{ki},\overline{a}_{j-1};\beta\bigr)\right)\nonumber\\
&=&-\sum_{i=1}^{n_k}\sum_{j=1}^J
E\left(w_{kj}\left(\frac{\partial}{\partial \beta} \mu_{kij}(X_{ki},\overline{A}_{kj-1};\beta)\right)^\top \frac{\partial}{\partial \beta}\mu_{kij}(X_{ki},\overline{A}_{kj-1};\beta)/V\bigl(X_{ki},\overline{a}_{j-1};\beta\bigr)\right)\nonumber
\end{eqnarray*}
because of equation~(\ref{EE1}).

\section{Finite-sample corrections}\label{finitesample}

The sandwich estimator of the variance is known to regularly underestimate the true finite sample variance (\cite{mackinnon1985some}, \cite{li2015small}). Several adjustments have been proposed. We apply the df- or degrees-of-freedom correction (\cite{mackinnon1985some}, \cite{li2015small}): the conservative estimator of the variance is multiplied by a factor $K/(K-d-p)$, with $K$ the number of clusters, $d$ the number of parameters in the outcome model (Assumption~\ref{MSM}), and $p$ the number of parameters in the propensity score model (Assumption~\ref{prop}). For the consistent estimator, the conservative estimator of the variance (but not the correction term) is multiplied by a factor $K/(K-d-p)$. For the consistent estimator of the variance, minus the correction term (\ref{subtr}) is always negative semi-definite. To improve finite sample coverage this correction term is multiplied by a factor $(K-d-p)^2/K^2$: the square of the inverse correction factor for the positive semi-definite conservative variance. Moreover, following \cite{li2015small}, for all confidence intervals, instead of the 97.5\% quantile of the normal distribution, the 97.5\% quantile of the t-distribution with $K-d-p$ degrees of freedom is used. For the estimators based on stabilized weights, $K-d-p$ is replaced by $K-d-p-q$, with $q$ the number of parameters in the model for the numerator of the weights (Assumption~\ref{propnum}). 

\section{Programming the consistent variance estimator}\label{programming}

The first term (\ref{cons}) in the variance (\ref{g-asvar}) is typically provided by standard software as the sandwich- or robust estimator of the variance, ignoring estimation of the weights.

To program the correction term in equation~(\ref{g-asvar}), one estimates $-E\left(U_{1k}U_{2k}^\top\right)$ by $P_K U_{1k}U_{2k}^\top$, decreasing noise by restricting to the relevant terms in $U_{2k}$ as in equation~(\ref{g-U1der}) in Web~Appendix~\ref{proofs}, that is: for each term indexed by $j$ in $U_{1k}$, only terms in $U_{2k}$ with time index $\leq j-1$ contribute. $\left(EU_{2k}^{\otimes 2}\right)^{-1}$ is estimated using the estimator for the variance of $\hat{\eta}$ from standard software,
\begin{equation}\label{varetahat}
\;\hspace{-1.5cm}\hat{E}\bigl(U_{2k}^{\otimes 2}\bigr)=\bigl(\widehat{{\rm ASVAR}}(\hat{\eta})\bigr)^{-1} =\bigl(\widehat{{\rm VAR}}(\hat{\eta}) K\bigr)^{-1},
\end{equation}
with $\widehat{{\rm VAR}}(\hat{\eta})$ provided by the standard software used to estimate $\eta$. 
This follows from classical theory on the partial Fisher information, or Theorem~\ref{VAReta}. In settings with independent observations ($n_k=1$ for all $k$), this becomes $
\hat{E}\bigl(U_{2k}^{\otimes 2}\bigr)=(\widehat{{\rm ASVAR}}(\hat{\eta}))^{-1}=(\widehat{{\rm VAR}}(\hat{\eta}) N)^{-1}$,
with $N$ the number of participants.

Standard software may not always provide the ``bread'' of the sandwich estimator,\linebreak $\bigl(\hat{E}\frac{\partial}{\partial \beta}U_{1k}(\beta,\eta)\bigr)^{-1}$, so this may have to be programmed separately 
using Theorem~\ref{Eddbeta}.

In summary, the variance of $\hat{\beta}$ can be \emph{consistently} estimated by the sandwich estimator of the variance ignoring estimation of the weights minus
\begin{equation*}
\Bigl(P_K \left.\frac{\partial}{\partial \beta}\right|_{\beta=\hat{\beta}}U_{1k}(\beta,\hat{\eta})\Bigr)^{-1}
\hat{E}\bigl(U_{1}U_{2}^\top\bigr)
\widehat{{\rm VAR}}(\hat{\eta})\hat{E}\left(U_{1}U_{2}^\top\right)^\top \Bigl(P_K \left.\frac{\partial}{\partial \beta}\right|_{\beta=\hat{\beta}}U_{1k}(\beta,\hat{\eta})\Bigr)^{-1\,\top}.
\end{equation*}

\section{Gain from using the consistent estimator of the variance when $Z$ predicts $Y$}
\label{GainAppGen}

Suppose that for some $j$ and $m<j$, $Z^{(\overline{a}_{j})}_{km}$ is correlated with $Y_{kij}^{(\overline{a}_{j})}$ given $X_{k}$. This is the type of setting where \cite{Landr} report gains in the time-independent setting. That using the consistent variance instead of the conservative variance can be expected to lead to gains in precision in our time-dependent setting can be seen as follows.


Use the expression for $U_1$ of equation~(\ref{U1}). For a term $U^{(\overline{a}_{j-1})}_{1k}$ in $U_1$ of equation~(\ref{U1}) with $j$ and $\overline{a}_{j-1}$, product terms with $Z_{km}\bigl(A_{km}-p_{km}\bigr)$ in $U_2$ for which $m\geq j$ have expectation $0$, as shown in equation~(\ref{mgeqj0}). For a term in $U_1$ of equation~(\ref{U1}) with $j$ and $\overline{a}_{j-1}$, for a product term with $Z_{km}\bigl(A_{km}-p_{km}\bigr)$ in $U_2$ for which $m<j$, focusing first on unstabilized weights, let 
\begin{equation*}
h(X_k,\overline{a}_{j-1};\beta)= \Bigl(\frac{\partial}{\partial \beta} \mu_{kij}(X_{ki},\overline{a}_{j-1};\beta)\Bigr)^\top / V\bigl(X_{ki},\overline{a}_{j-1};\beta\bigr).
\end{equation*}
\begin{eqnarray*}
\lefteqn{E\left(U^{(\overline{a}_{j-1})}_{1k} Z_{km}\bigl(A_{km}-p_{km}\bigr)\right)}\\
&=&E\Bigl( 1_{\overline{A}_{kj-1}=\overline{a}_{j-1}}
w_{kj}\Bigl(\left.\frac{\partial}{\partial \beta}\right|_{\beta^*} \mu_{kij}(X_{ki},\overline{a}_{j-1};\beta)\Bigr)^\top \frac{(Y_{kij}-\mu_{kij}(X_{ki},\overline{a}_{j-1};\beta^*))}{V\bigl(X_{ki},\overline{a}_{j-1};\beta^*\bigr)} Z_{km}\bigl(A_{km}-p_{km}\bigr)\Bigr)\\
&=&E\Bigl( 1_{\overline{A}_{kj-1}=\overline{a}_{j-1}}
w_{kj}\bigl(\overline{Z}_{kj-1},\overline{a}_{j-1}\bigr)\Bigl(\left.\frac{\partial}{\partial \beta}\right|_{\beta^*} \mu_{kij}(X_{ki},\overline{a}_{j-1};\beta)\Bigr)^\top \frac{(Y^{(\overline{a}_{j-1})}_{kij}-\mu_{kij}(X_{ki},\overline{a}_{j-1};\beta^*))}{V\bigl(X_{ki},\overline{a}_{j-1};\beta^*\bigr)}\\
&&\;\;\;\;\;\;\;Z^{(\overline{a}_{m-1})}_{km}\bigl(a_{m}-p_{m}\bigl(Z_{km}^{(\overline{a}_{m-1})},\overline{a}_{m-1}\bigr)\bigr)\Bigr)\\
&=&E\Bigl( 1_{\overline{A}_{kj-1}=\overline{a}_{j-1}}
w_{kj}\bigl(\overline{Z}_{kj-1},\overline{a}_{j-1}\bigr)h(X_{ki},\overline{a}_{j-1};\beta^*)\bigl(a_{m}-p_{m}\bigl(Z_{km}^{(\overline{a}_{m-1})},\overline{a}_{m-1}\bigr)\bigr)\\
&&\;\;\;\;\;\;\;\;\;\;\;\;\;Z^{(\overline{a}_{m-1})}_{km}\Bigl(Y^{(\overline{a}_{j-1})}_{kij}-\mu_{kij}(X_{ki},\overline{a}_{j-1};\beta^*)\Bigr)
\Bigr)\\
&=&E\Bigl(E\Bigl[ 1_{\overline{A}_{kj-1}=\overline{a}_{j-1}}
w_{kj}\bigl(\overline{Z}_{kj-1},\overline{a}_{j-1}\bigr)h(X_{ki},\overline{a}_{j-1};\beta^*)\bigl(a_{m}-p_{m}\bigl(Z_{km}^{(\overline{a}_{m-1})},\overline{a}_{m-1}\bigr)\bigr)\\
&&\;\;\;\;\;\;\;\;\;\;\;\;\;Z^{(\overline{a}_{m-1})}_{km}\Bigl(Y^{(\overline{a}_{j-1})}_{kij}-\mu_{kij}(X_{ki},\overline{a}_{j-1};\beta^*)\Bigr)
\mid \overline{A}_{kj-2},\overline{L}_{kj-1}\Bigr]\Bigr)\\
&=&E\Bigl(1_{\overline{A}_{kj-2}=\overline{a}_{j-2}}w_{kj}\bigl(\overline{Z}_{kj-1},\overline{a}_{j-1}\bigr)h(X_{ki},\overline{a}_{j-1};\beta^*)E\Bigl[1_{A_{kj-1}=a_{j-1}}
 \mid \overline{A}_{kj-2},\overline{L}_{kj-1}\Bigr]\\
&&\;\;\;\;\;\;\;\;\;\;\;\;\; E\Bigl[\bigl(a_{m}-p_{m}\bigl(Z_{km}^{(\overline{a}_{m-1})},\overline{a}_{m-1}\bigr)\bigr)Z^{(\overline{a}_{m-1})}_{km}\bigl(Y^{(\overline{a}_{j-1})}_{kij}-\mu_{kij}(X_{ki},\overline{a}_{j-1};\beta^*)\bigr)\mid \overline{A}_{kj-2},\overline{L}_{kj-1}\Bigr]\Bigr)\\
&=&
E\Bigl(1_{\overline{A}_{kj-2}=\overline{a}_{j-2}}
w_{kj-1}\bigl(\overline{Z}_{kj-2},\overline{a}_{j-2}\bigr)h(X_{ki},\overline{a}_{j-1};\beta^*)\\
&&\;\;\;\;\;\;\;\;\;\;\;\;\;E\Bigl[\bigl(a_{m}-p_{m}\bigl(Z_{km}^{(\overline{a}_{m-1})},\overline{a}_{m-1}\bigr)\bigr)Z^{(\overline{a}_{m-1})}_{km}\bigl(Y^{(\overline{a}_{j-1})}_{kij}-\mu_{kij}(X_{ki},\overline{a}_{j-1};\beta^*)\bigr)\mid \overline{A}_{kj-2},\overline{L}_{kj-1}\Bigr]\Bigr)\\
&=&
E\Bigl(1_{\overline{A}_{kj-2}=\overline{a}_{j-2}}
w_{kj-1}\bigl(\overline{Z}_{kj-2},\overline{a}_{j-2}\bigr)h(X_{ki},\overline{a}_{j-1};\beta^*)\\
&&\;\;\;\;\;\;\;\;\;\;\;\;\; 
\bigl(a_{m}-p_{m}\bigl(Z_{km}^{(\overline{a}_{m-1})},\overline{a}_{m-1}\bigr)\bigr)Z^{(\overline{a}_{m-1})}_{km}\bigl(Y^{(\overline{a}_{j-1})}_{kij}-\mu_{kij}(X_{ki},\overline{a}_{j-1};\beta^*)\bigr)\Bigr)\\
&=&
E\Bigl(E\Bigl[1_{\overline{A}_{kj-2}=\overline{a}_{j-2}}
w_{kj-1}\bigl(\overline{Z}_{kj-2},\overline{a}_{j-2}\bigr)h(X_{ki},\overline{a}_{j-1};\beta^*)\bigl(a_{m}-p_{m}\bigl(Z_{km}^{(\overline{a}_{m-1})},\overline{a}_{m-1}\bigr)\bigr)\\
&&\;\;\;\;\;\;\;\;\;\;\;\;\;
Z^{(\overline{a}_{m-1})}_{km}\bigl(Y^{(\overline{a}_{j-1})}_{kij}-\mu_{kij}(X_{ki},\overline{a}_{j-1};\beta^*)\bigr)\mid \overline{A}_{kj-3},\overline{L}_{kj-2}\Bigr]\Bigr)\\
&=&.... \\
&=&
E\Bigl(h(X_{ki},\overline{a}_{j-1};\beta^*)\bigl(a_{m}-p_{m}\bigl(Z_{km}^{(\overline{a}_{m-1})},\overline{a}_{m-1}\bigr)\bigr)
Z^{(\overline{a}_{m-1})}_{km}\bigl(Y^{(\overline{a}_{j-1})}_{kij}-\mu_{kij}(X_{ki},\overline{a}_{j-1};\beta^*)\bigr)\Bigr)\\
&=&
E\Bigl(E\Bigl[h(X_{ki},\overline{a}_{j-1};\beta^*)\bigl(a_{m}-p_{m}\bigl(Z_{km}^{(\overline{a}_{m-1})},\overline{a}_{m-1}\bigr)\bigr)
Z^{(\overline{a}_{m-1})}_{km}\bigl(Y^{(\overline{a}_{j-1})}_{kij}-\mu_{kij}(X_{ki},\overline{a}_{j-1};\beta^*)\bigr)\mid X_k\Bigr]\Bigr)\\
&=&E\Bigl(h(X_{ki},\overline{a}_{j-1};\beta^*)\text{ COV}\Bigl[\bigl(a_{m}-p_{m}\bigl(Z_{km}^{(\overline{a}_{m-1})},\overline{a}_{m-1}\bigr)\bigr)Z^{(\overline{a}_{m-1})}_{km},Y^{(\overline{a}_{j-1})}_{kij}\mid X_{k}\Bigr]\Bigr).
\end{eqnarray*}
The second equality uses consistency so that on $\overline{A}_{j-1}=\overline{a}_{j-1}$, the outcomes and $Z$ until time~$j$ equal the counterfactual outcomes and counterfactual $Z$ under $\overline{a}_{j-1}$. The third equality uses the definition of $h$. The fourth equality uses the Law of Iterated Expectations. The fifth equality the fact that the first factors depend deterministically on $(\overline{A}_{kj-2},\overline{L}_{kj-1})$, and No Unmeasured Confounding Assumption~\ref{nuc}. The sixth equality uses the definition of the (unstabilized) weights. The seventh equality uses the Law of Iterated Expectations and the fact that the first factors depend deterministically on $(\overline{A}_{kj-2},\overline{L}_{kj-1})$. The $\ldots$ indicate that the conditioning process is repeated by conditioning on $(\overline{A}_{kj-3},\overline{L}_{kj-2})$, $(\overline{A}_{kj-4},\overline{L}_{kj-3})$, $\ldots$, $(\overline{A}_{k0},\overline{L}_{k1})$, arriving at the tenth equality. The eleventh equality uses the Law of Iterated Expectations. The twelfth equality uses that $X_{ki}$ depends deterministically on $X_k$, and that $\mu_{kij}$ is the conditional expectation of $Y^{(\overline{a}_{j-1})}_{kij}$ given $X_k$.

For stabilized weights, the numerator of the weights, a function of $X_k$ and $\overline{a}_{j-1}$, is added to the numerator and can be included in $h$.

\section{Gain when $Z$ predicts $Y$ but not $A$ given $X$}
\label{GainApp}

Suppose that for each $j$, treatment $A_{kj}$ is not predicted by $Z_{kj}$ given $\bigl(X_{k},\overline{A}_{kj-1}\bigr)$ but $Z^{(\overline{a}_{j})}_{km}$ is correlated with $Y_{kij}^{(\overline{a}_{j})}$ given $X_{k}$ for some $m<j$. Including $Z_{kj}$ in the propensity score for $A_{kj}$ can be expected to lead to gains in precision in this setting, and this gain in precision is picked up by the consistent estimator of the variance but not by the conservative estimator of the variance. First, it is not picked up by the conservative estimator of the variance, which only depends on the true propensity score, which is not impacted by adding $Z_{kj}$ to the treatment prediction model. It is picked up by the consistent estimator of the variance, because that estimator of the variance is consistent.

This can be seen as follows. If
\begin{equation}
Z_{kj}\cip A_{kj}\mid X_k,\overline{A}_{kj-1} \text{ for each } j,\label{ZnotpredA}    
\end{equation}
that is, $Z_{kj}$ does not predict treatment $A_{kj}$ given $X_k$ and $\overline{A}_{kj-1}$, the true $p_j$ depends on $Z_{kj}$ only through $X_k$. Combining with the result in Web-appendix~\ref{GainAppGen}, it follows that for $m<j$,
\begin{eqnarray*}
\lefteqn{E\left(U^{(\overline{a}_{j-1})}_{1k} Z_{km}\bigl(A_{km}-p_{km}\bigr)\right)}\\
&=&E\Bigl(h(X_{ki},\overline{a}_{j-1};\beta^*)\text{ COV}\Bigl[\bigl(a_{m}-p_{m}\bigl(Z_{km}^{(\overline{a}_{m-1})},\overline{a}_{m-1}\bigr)\bigr)Z^{(\overline{a}_{m-1})}_{km},Y^{(\overline{a}_{j-1})}_{kij}\mid X_{k}\Bigr]\Bigr)\\
&=&E\Bigl(h(X_{ki},\overline{a}_{j-1};\beta^*)\text{ COV}\Bigl[\bigl(a_{m}-p_{m}\bigl(X_{k},\overline{a}_{m-1}\bigr)\bigr)Z^{(\overline{a}_{m-1})}_{km},Y^{(\overline{a}_{j-1})}_{kij}\mid X_{k}\Bigr]\Bigr)\\
&=&E\Bigl(h(X_{ki},\overline{a}_{j-1};\beta^*)\bigl(a_{m}-p_{m}\bigl(X_{k},\overline{a}_{m-1}\bigr)\bigr)\text{ COV}\Bigl[Z^{(\overline{a}_{m-1})}_{km},Y^{(\overline{a}_{j-1})}_{kij}\mid X_{k}\Bigr]\Bigr).
\end{eqnarray*}

Thus, even if the true propensity score does not change by including $Z_{kj}$ in the propensity score model, a gain can be expected from including it if $Z$ and future $Y$ are correlated under some time-dependent treatment regimens.

\section{No gain when $Z$ does not predict $Y$ given $X$}
\label{NogainApp}

Appendix~\ref{NogainApp} proves that there is no gain from estimating the propensity score when the covariates in the treatment prediction model do not predict $Y$ given $X$, that is, if for each~$j$, \begin{equation}\label{LnotpredY} Y_{kij}^{(\overline{a})} \cip \overline{Z}^{(\overline{a})}_{kj-1}\mid X_{k}.\end{equation}
This follows because as shown below, in such settings, $EU_1U_2^\top=0$.

Combining equation~(\ref{LnotpredY}) with the result in Web-appendix~\ref{GainAppGen}, it follows that for $m<j$,
\begin{eqnarray*}
\lefteqn{E\left(U^{(\overline{a}_{j-1})}_{1k} Z_{km}\bigl(A_{km}-p_{km}\bigr)\right)}\\
&=&E\Bigl(h(X_{ki},\overline{a}_{j-1};\beta^*)\text{ COV}\Bigl[\bigl(a_{m}-p_{m}\bigl(Z_{km}^{(\overline{a}_{m-1})},\overline{a}_{m-1}\bigr)\bigr)Z^{(\overline{a}_{m-1})}_{km},Y^{(\overline{a}_{j-1})}_{kij}\mid X_{k}\Bigr]\Bigr)\\
&=&E\Bigl(h(X_{ki},\overline{a}_{j-1};\beta^*)\cdot 0\Bigr)=0.
\end{eqnarray*}

Combining, it follows that $EU_{1k}U_{2k}^\top=0$, so that the variance correction term~(\ref{subtr}) equals $0$.
Thus, under No Unmeasured Confounding Assumption~\ref{nuc} in settings where given $X_k$, the time dependent covariates $\overline{L}^{(\overline{a})}_{kj-1}$ do not predict the outcomes $Y_{kij}^{(\overline{a})}$, that is, if for all $j$ equation~(\ref{LnotpredY}) holds, the correction term is $0$ and there is no asymptotic gain from estimating $\eta$. The simulations presented in Table~\ref{tabWhenGain} confirm this.


\section{Variance estimation implemented in the simulations}
\label{Simulationapp}

This Web-appendix describes how in the simulations of Section~\ref{Simulation}, the conservative estimator of the variance was implemented (Web-appendix~\ref{ConservSim}), and also how the consistent variance of the variance was implemented (Web-appendix~\ref{ConsistSim}).

\subsection{Conservative estimator of the variance in the simulations}\label{ConservSim}

In the simulations of Section~\ref{Simulation},
\begin{eqnarray*}
U_{1k}\left(\beta,\eta\right)&=&\sum_{i=1}^{n_k}\sum_{j=1}^2\sum_{\overline{a}_{j-1}} 1_{\overline{A}_{kj-1}=\overline{a}_{j-1}}
w_{kj-1}\left(\eta\right)
\left(\begin{array}{c}
     1\\
     a_0\\
     a_11_{j=2}
\end{array}\right) \left(Y_{kij}-\left(\beta_0+\beta_1 a_{0}+ \beta_2 1_{j=2} a_1\right)\right)\\
&=&\sum_{i=1}^{n_k}\sum_{j=1}^2 
w_{kj-1}\left(\eta\right)
\left(\begin{array}{c}
     1\\
     A_{k0}\\
     A_{k1}1_{j=2}
\end{array}\right) \left(Y_{kij}-\left(\beta_0+\beta_1 A_{k0}+ \beta_2 1_{j=2} A_{k1}\right)\right)\\
&=&\sum_{i=1}^{n_k}
1
\left(\begin{array}{c}
     1\\
     A_0\\
     0
\end{array}\right) \left(Y_{ki1}-\left(\beta_0+\beta_1 A_{0}\right)\right)+\\
&&+\sum_{i=1}^{n_k}
w_{k1}\left(\eta\right)
\left(\begin{array}{c}
     1\\
     A_0\\
     A_1
\end{array}\right) \left(Y_{ki2}-\left(\beta_0+\beta_1 A_{0}+\beta_2 A_1\right)\right),
\end{eqnarray*}
because the weights are equal to $1$ for $j=1$. Moreover, 
\begin{eqnarray*}
\frac{\partial}{\partial\beta} U_{1k}\left(\beta,\eta\right)
&=&-\sum_{i=1}^{n_k}
1
\left(\begin{array}{c}
     1\\
     A_0\\
     0
\end{array}\right)^{\otimes 2}
-\sum_{i=1}^{n_k}
w_{k1}\left(\eta\right)
\left(\begin{array}{c}
     1\\
     A_0\\
     A_1
\end{array}\right)^{\otimes 2},
\end{eqnarray*}
\begin{eqnarray*}
U_{1k}\left(\beta,\eta\right)^{\otimes 2}
&=&\sum_{i=1}^{n_k}\sum_{j=1}^2 w_{kj-1}\left(\eta\right)\left(\begin{array}{c} 1\\ A_{k0}\\ A_{k1} 1_{j=2}\end{array}\right)\left(Y_{kij}-\left(\beta_0+\beta_1 A_{k0}+\beta_2 A_{k1} 1_{j=2}\right)\right)\cdot\\
&&\hspace*{0.2cm}\cdot \sum_{m=1}^{n_k}\sum_{p=1}^2 w_{kp-1}\left(\eta\right)\left(\begin{array}{c} 1\\ A_{k0}\\ A_{k1} 1_{p=2}\end{array}\right)^\top\left(Y_{kmp}-\left(\beta_0+\beta_1 A_{k0}+\beta_2 A_{k1} 1_{p=2}\right)\right)\\
&=&\sum_{i=1}^{n_k}\sum_{j=1}^2\sum_{m=1}^{n_k}\sum_{p=1}^2 w_{kj-1}\left(\eta\right) w_{kp-1}\left(\eta\right)\left(\begin{array}{c} 1\\ A_{k0}\\ A_{k1} 1_{j=2}\end{array}\right)^{\otimes 2}\\
&&\cdot\left(Y_{kij}-\left(\beta_0+\beta_1 A_{k0}+\beta_2 A_{k1} 1_{j=2}\right)\right) \left(Y_{kmp}-\left(\beta_0+\beta_1 A_{k0}+\beta_2 A_{k1} 1_{p=2}\right)\right)
,
\end{eqnarray*}
\begin{equation*}
\text{and }\;\;\;\;\;\;\;\;\;\;\;\;\;\;\;\;\;\;\frac{\partial}{\partial \beta} U_{1k}\left(\beta,\eta\right)
=-\sum_{i=1}^{n_k}\sum_{j=1}^2
w_{kj-1}\left(\eta\right)
\left(\begin{array}{c}
     1\\
     A_{k0}\\
     A_{k1}1_{j=2}
\end{array}\right)^{\otimes 2}.
\end{equation*}
The conservative sandwich estimator of the variance of $\beta$ in this setting now follows from equation~(\ref{cons}). 

The robust estimator of the variance, not accounting for estimation of the weights, was manually programmed using the parameter estimates from PROC GENMOD. The results were confirmed by estimating the variance using PROC GENMOD with a REPEATED statement for clustering within cluster and an independent covariance structure, which automatically also clusters for repeated measurements within participants.

\subsection{Consistent estimator of the variance in the simulations}\label{ConsistSim}

In the simulations of Section~\ref{Simulation},
the consistent variance, accounting for estimation of the weights, is programmed using
\begin{equation*} U_{2k}(\eta)=\left(\begin{array}{ccc}1 & \tilde{Y}_{k1}&A_{k0}\end{array}\right)^\top \left(A_{k1}-p_{k1}\left(\eta\right)\right),
\end{equation*}
\begin{eqnarray*}
EU_{1k}U_{2k}^\top&=&\sum_{i=1}^{n_k}\sum_{j=1}^2 E\left(w_{kj-1}\left(\eta\right)\left(\begin{array}{c}
     1\\
     A_{k0}\\
     A_{k1}1_{j=2}
\end{array}\right) \left(Y_{kij}-\mu_{kij}(\beta)\right) \left(\begin{array}{c} 1\\ \tilde{Y}_{k1}\\A_{k0}\end{array}\right)^\top
\left(A_{k1}-p_{k1}(\eta)\right)\right)\\
&=&\sum_{i=1}^{n_k}E\left(w_{k1}\left(\eta\right)\left(\begin{array}{c}
     1\\
     A_{k0}\\
     A_{k1}
\end{array}\right) \left(Y_{ki2}-\mu_{ki2}(\beta)\right) \left(\begin{array}{c} 1\\ \tilde{Y}_{k1}\\A_{k0}\end{array}\right)^\top
\left(A_{k1}-p_{k1}\left(\eta\right)\right)\right).
\end{eqnarray*}
That $j=1$ can be omitted leading to the second line follows from conditioning on $(A_{k0},\tilde{Y}_{k1})$, which fixes everything except for $A_{k1}$, which has conditional expectation $p_{k1}\left(\eta\right)$.

\subsection{Additional information on the main simulation setting}

Figure~1 displays the estimated true propensity score distribution for $P\bigl(A_{k1}=1|\tilde{Y}_{k1},A_{k0}\bigr)$, estimated based on the true propensity score for $400\times 5,000$ independently simulated clusters. In this sample, the minimum value of the true propensity score was 0.067 and the maximum was 0.924.

\begin{figure}[H]
    \centering
        \caption{Distribution of the true propensity scores, $P\bigl(A_{k1}=1\mid \tilde{Y}_{k1},A_{k0}\bigr)$}
    \includegraphics[scale=0.8,angle=0]{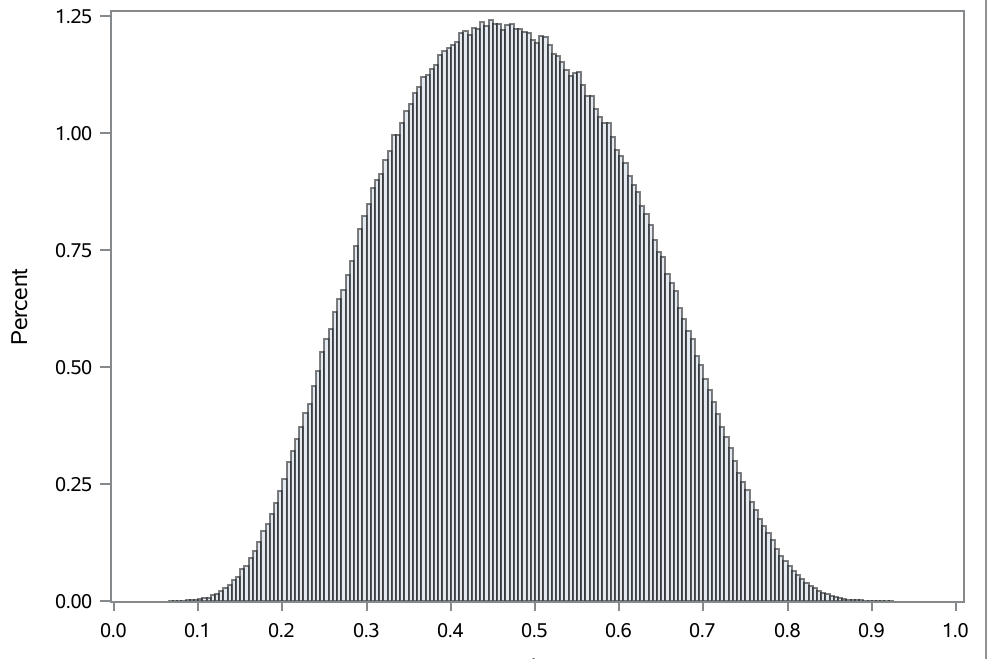}
    \label{fig:prop}
\end{figure}

\subsection{Additional simulation results}\label{simApp}

This section provides simulation results for three additional settings. Table~\ref{tabK800} presents the same simulation scenario as Table~\ref{tab:K400}, except that the number of clusters is 800 instead of 400.

\begin{table}[H]
    \centering
    \caption{Simulation results for K=800, standard simulation setting}
    \includegraphics[width=1\linewidth]{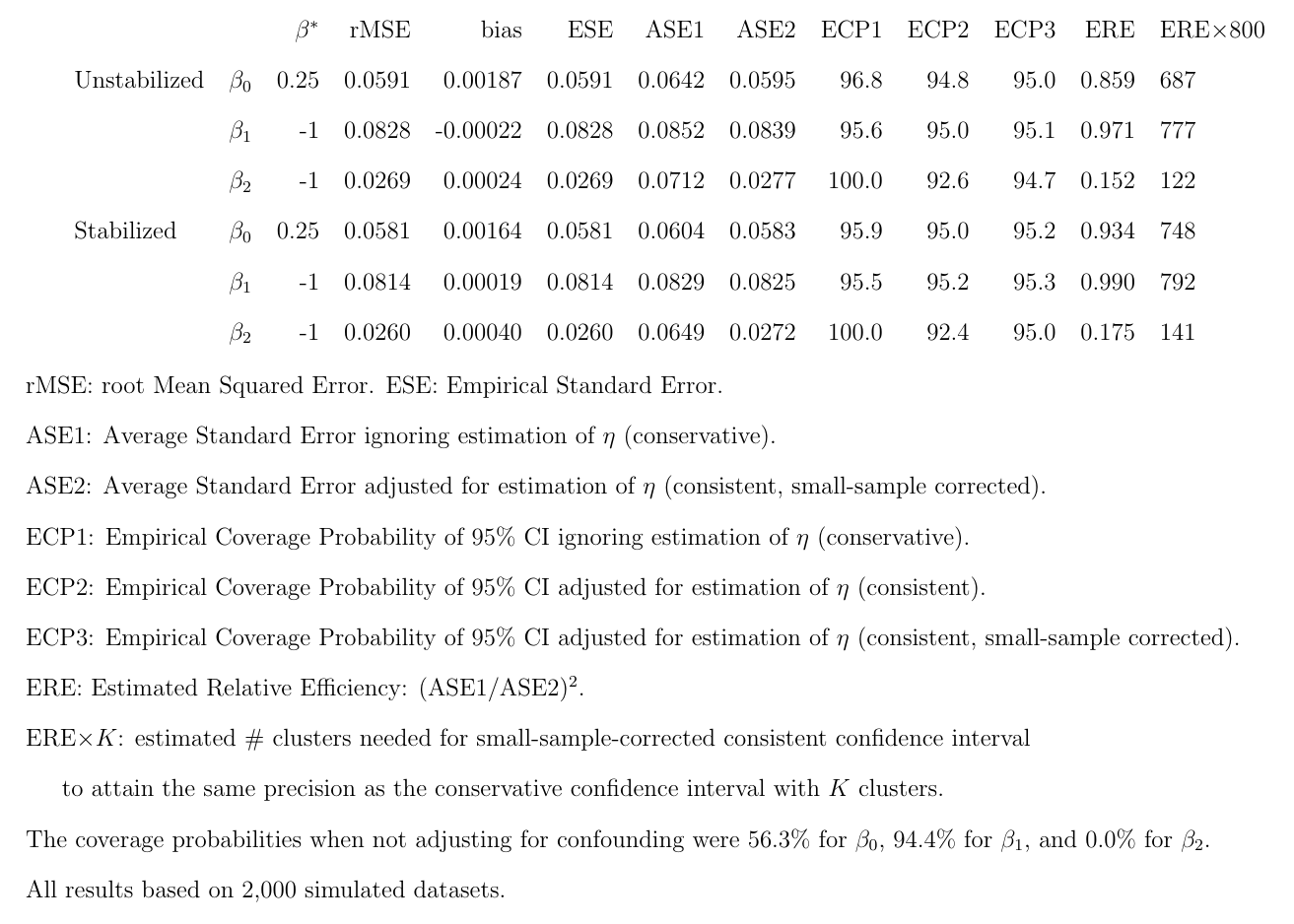}
\label{tabK800}
\end{table}

Table~\ref{tab:Table6} presents the same simulation scenario as Table~\ref{tab:K400}, except that the number of clusters is 1200 instead of 400 and the number of individuals per cluster is 4 instead of 3.

\begin{table}[H]
    \centering
    \caption{Simulation results for 1200 clusters of size 4, standard simulation setting}
    \includegraphics[width=1\linewidth]{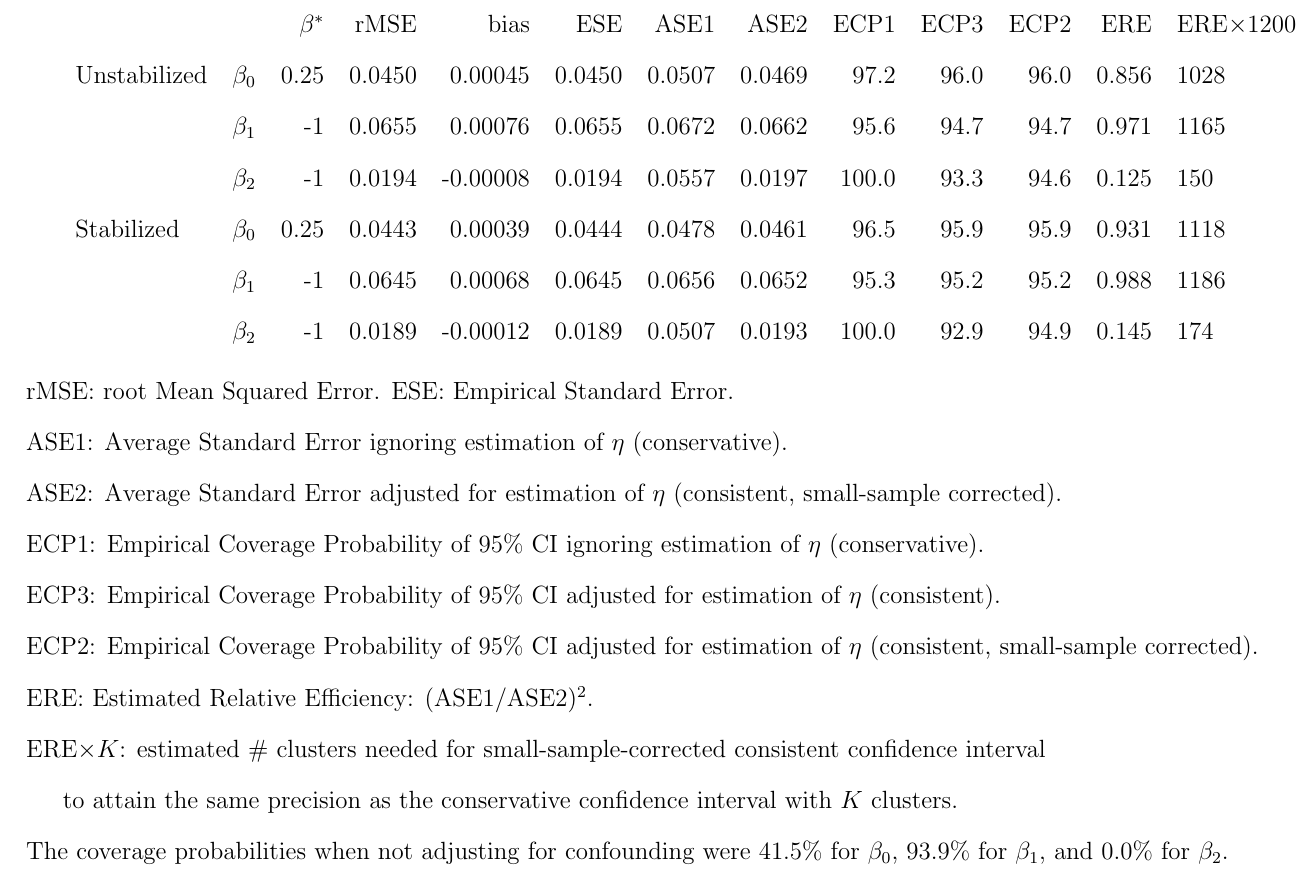}
    \label{tab:Table6}
\end{table}

$L_{k0}$ is not a confounder because $L_{k0}$ only predicts the treatment probabilities through $\tilde{Y}_{k1}$, and hence does not need to be included in the models for the weights. However, this may not be known to the investigators. In addition, it is sometimes said that including a predictor of the outcome but not the treatment in the treatment model could increase precision. The conservative estimator of the variance does not pick up this potentially increased precision, since it does not change $U_1$ or $\partial/\partial\beta \, U_1$. The consistent estimator of the variance does pick up a potentially increased precision: it is consistent. Hence, Table~\ref{tab:Table2} presents additional simulation results with $L_{k0}$ included in the treatment prediction model. 
That is, in the simulations reported in Table~\ref{tab:Table2}, the data generating process is the same as in the main text, but in the analyses, $L_{k0}$ is included as a predictor in the treatment model. Results are practically identical to those in Table~\ref{tabK800}.

\begin{table}[H]
    \caption{Simulation results for $K=800$ clusters of size 3: $L_{k0}$ included in the propensity score}
    \centering
       \includegraphics[scale=0.8,angle=0]{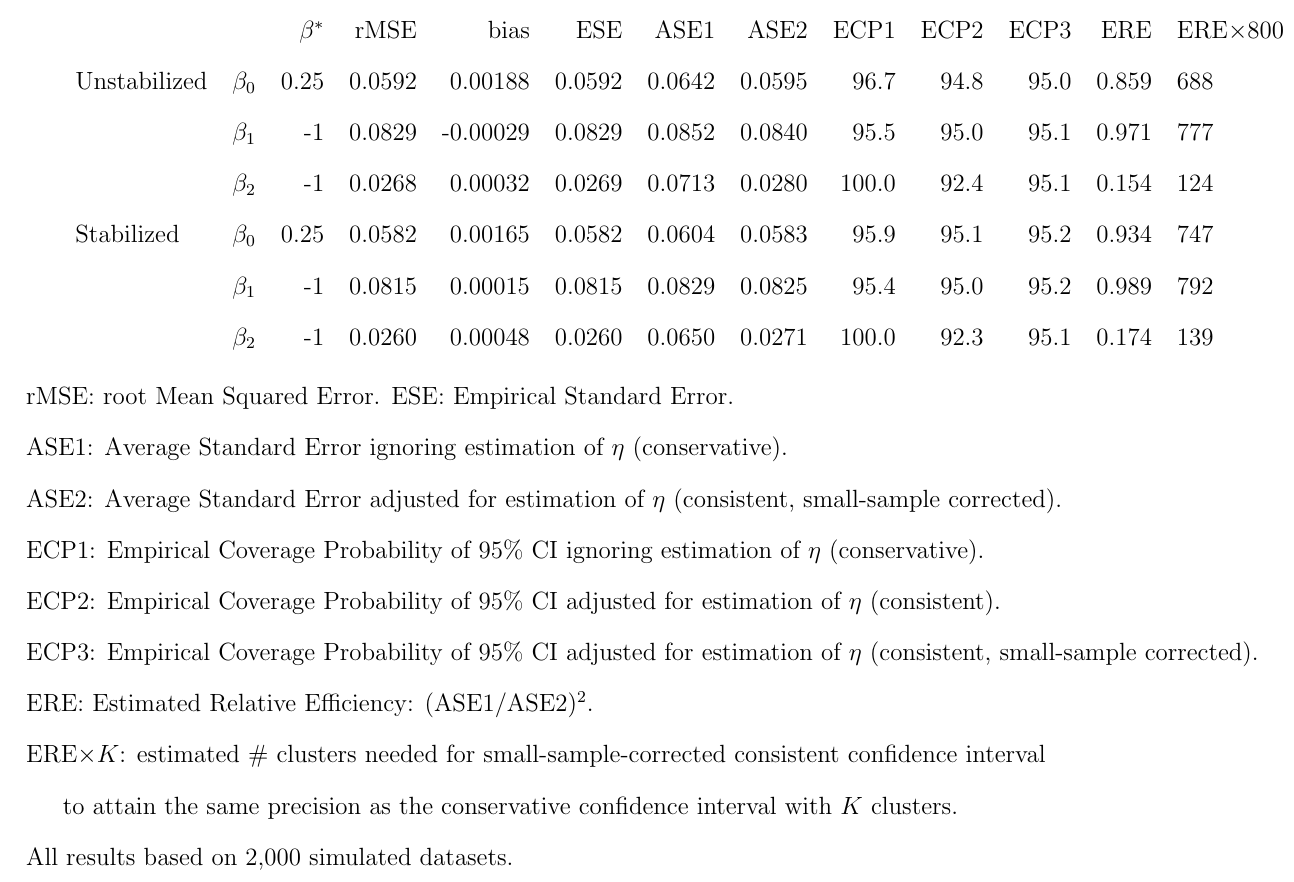}
    \label{tab:Table2}
\end{table}

In an additional simulation setting, the data were generated as follows:
\begin{itemize}
\item Participants grouped into $K=400$ clusters of size 3. A cluster-level error term for each cluster $k$: $b_k \sim N(0,0.25)$. The intra-cluster correlation within cluster is $0.25/(0.25+1+1) = 1/9=0.111$.
\item Visit 0 (Baseline): Cluster-level treatment with 200 treated and 200 untreated clusters at baseline.
\item Three independent participant-level error terms: $\epsilon_{ki}\sim N(0,1)$, $\epsilon_{ki1} \sim N(0,1)$ and $\epsilon_{ki2} \sim N(0,1)$.
\item Visit 1: Observed outcome is $Y_{ki1}= \beta_0  +\beta_{1} A_{k0}+ b_k + \epsilon_{ki}+\epsilon_{ki1}$ with $\pmb \beta = (0.25, -1)$. Let $\bar{Y}_{k1} = \sum_{i=1}^{n_k} Y_{ki1}/n_k$. Treatment $A_{k1}$ $\sim$ $\text{Bernoulli}(p_{a1})$ with $p_{a1}=\text{expit}(\gamma_0+\gamma_1\bar{Y}_{k1})$ with $\pmb \gamma = (0.5, 1)$; otherwise, $A_{k1}=0$.  
\item Visit 2: Observed outcome is $Y_{ki2}= \beta_0  +\beta_{1} A_{k1}+ b_k +\epsilon_{ki}+ \epsilon_{ki2}$. 
\end{itemize}

\begin{figure}[H]
    \centering
    \includegraphics[width=1\linewidth]{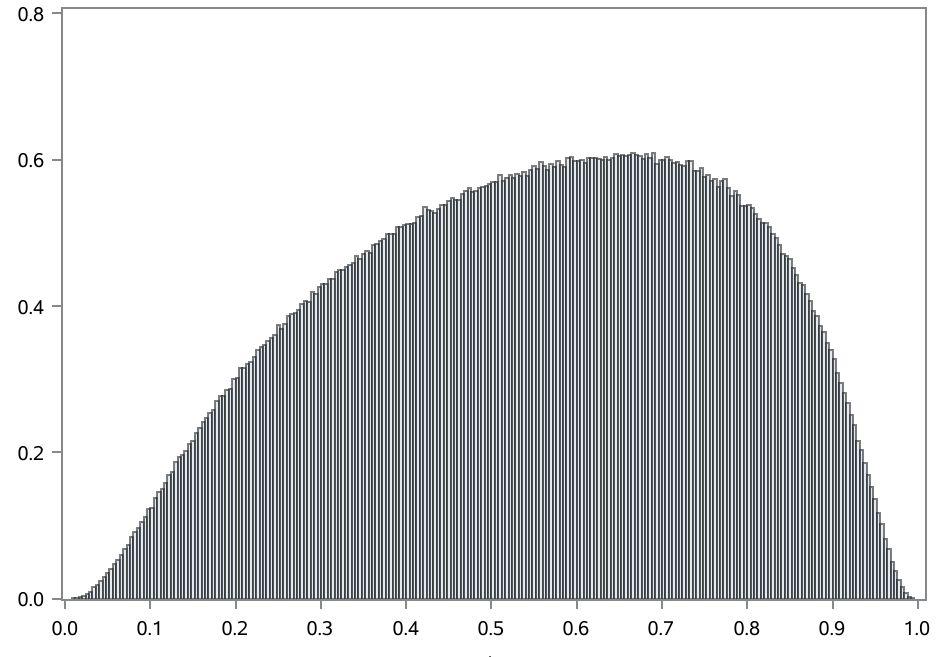}
\caption{Distribution of the true propensity scores, $P\bigl(A_{k1}=1\mid \tilde{Y}_{k1}\bigr)$, in the different simulation scenario}
    \label{propscen2}
\end{figure}
Figure~\ref{propscen2} displays the estimated true propensity score distribution for $P\bigl(A_{k1}=1|\tilde{Y}_{k1}\bigr)$, estimated based on the true propensity score for $400\times 10,000$ independently simulated clusters. In this sample, the minimum value of the true propensity score was 0.0088 and the maximum was 0.9960.
Figure~\ref{propscen2} raises suspicions of positivity violations. Table~\ref{tab:oldsims} reports the analysis results for this scenario. The coverage of the 95\% confidence interval based on the consistent estimator of the variance when using unstabilized weights is not perfect, possibly due to the combination of the sample size of $K=400$ clusters and the positivity violations.

\begin{table}[H]
    \centering
    \caption{Additional simulation setting}
    \includegraphics[width=1\linewidth]{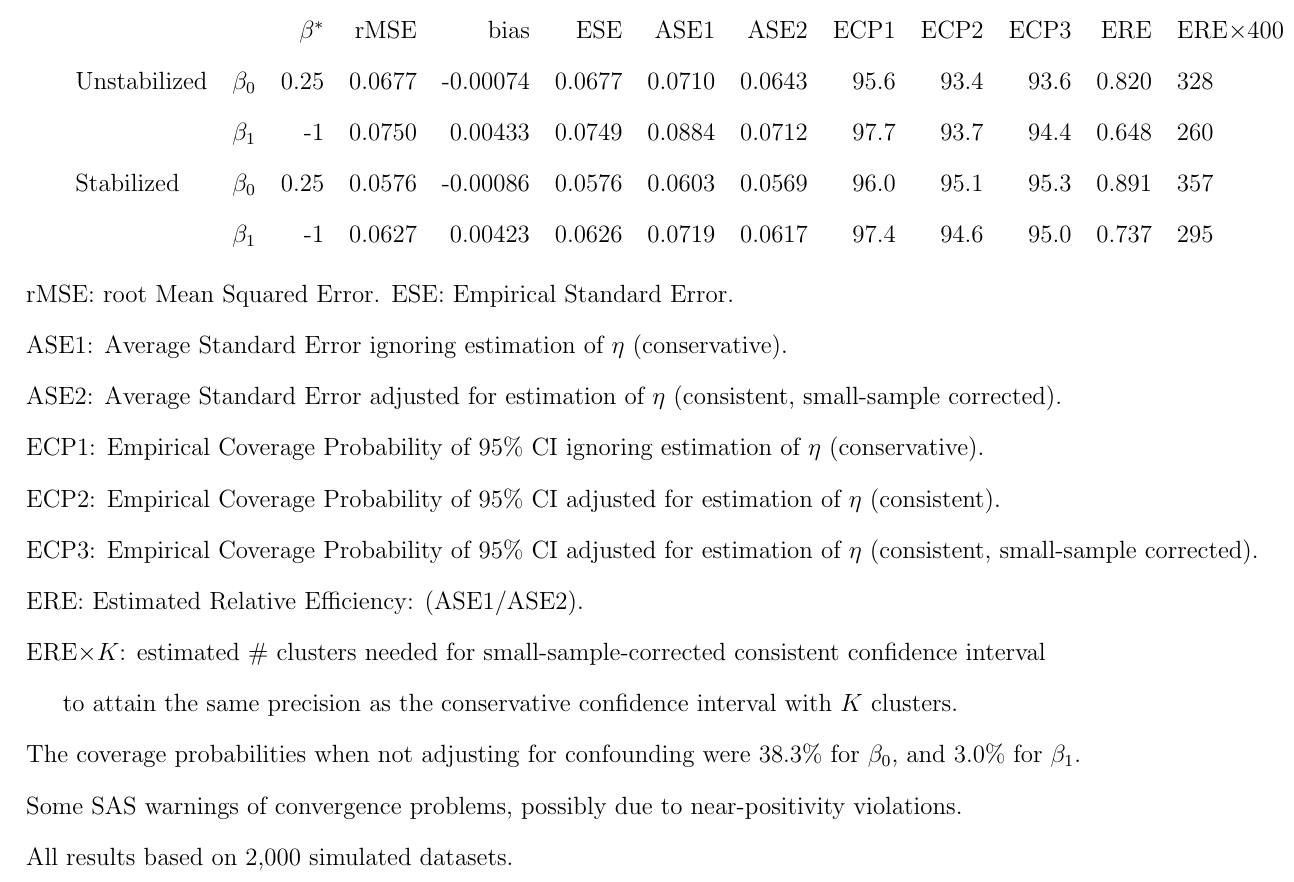}
    \label{tab:oldsims}
\end{table}


Table~\ref{tab:oldest} reports the results of the same simulation scenario as reported in Table~\ref{tab:oldsims}, except that if $A_{k0}=0$, $A_{k1}=0$. In a sample of $400\times 10,000$ independently simulated clusters, the minimum value of the true propensity score was 0.0102 and the maximum was 0.9888, raising similar suspicions of positivity violations as in the scenario of Table~\ref{tab:oldsims}. Here, the coverage of the 95\% confidence intervals based on the consistent estimator of the variance are all well within 94.0\%-96.0\%.

\begin{table}[H]
    \centering
    \caption{Additional simulation setting, and with $A_{k0}=0 \Rightarrow A_{k1}=0$}
    \includegraphics[width=1\linewidth]{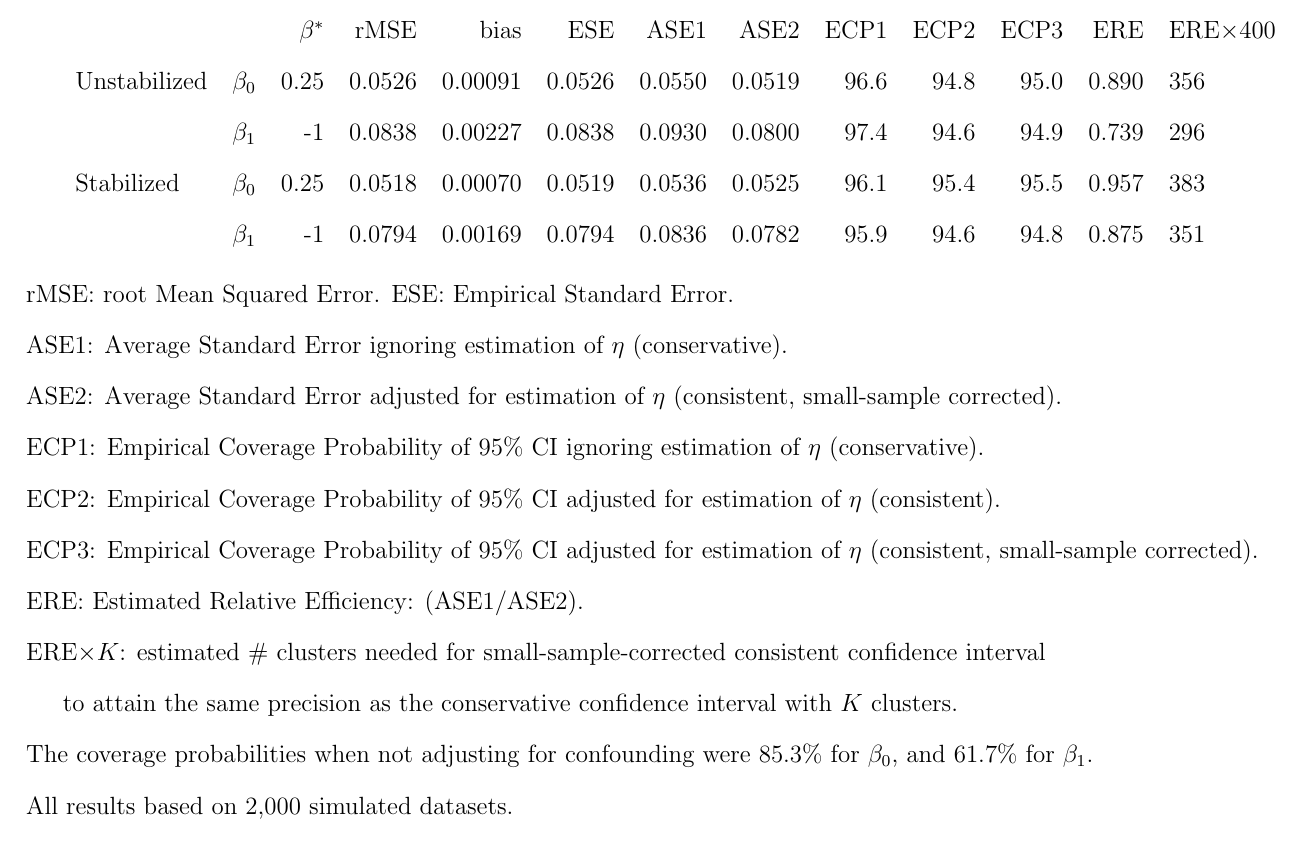}
    \label{tab:oldest}
\end{table}

\section{Additional details on the HPTN 037 Analysis}


Related papers \cite{buchanan2024assessing, hernandez2024overall} considered a wider covariate list to control for confounding, which resulted in the use of finite-sample corrections in the logistic regression estimation. The covariates included the following index covariates: any risk behavior reported at baseline, race, use of speedball with heroin at baseline, and number of injection days at baseline and the following network level covariates: prevalence of any risk behavior reported at baseline, average age, prevalence of nonwhite, prevalence of cocaine use, and prevalence of speedball with heroin. In this manuscript, the use of the score equations in the M-estimation required that a standard logistic regression was used. For completeness, we report the point estimates from the fully adjusted model here. The estimated overall effect for the initial intervention was $RR = 0.88$, while the estimated overall effect for the booster was $RR = 0.67$. Compared to the analysis reported in this manuscript, the estimated effects were slightly attenuated towards the null by adjusting for the full set of covariates.

\begin{figure}[htbp]
    \centering
    \caption{Distribution of the estimated network-level propensity scores in intervention networks in HPTN~037 for (a) first booster at 6-month visit and (b) second booster at 12-month visit.}
    \begin{minipage}[t]{0.48\textwidth}
        \centering
        \includegraphics[width=\textwidth]{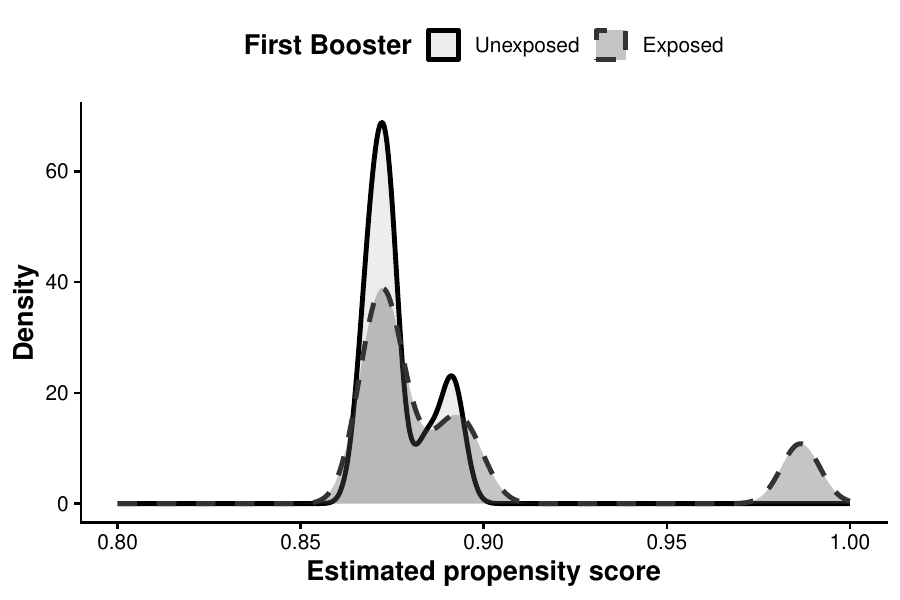}
    \end{minipage}
    \hfill
    \begin{minipage}[t]{0.48\textwidth}
        \centering
        \includegraphics[width=\textwidth]{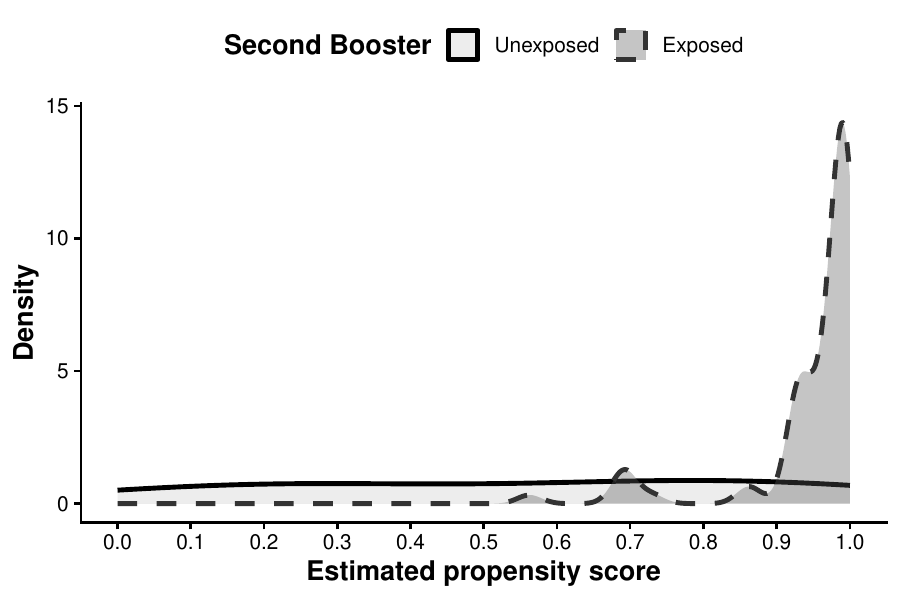}
    \end{minipage}
    \label{fig:propdistapp}
\end{figure}

\begin{table}[!htp]
\caption{Distribution of the weights employed in the Inverse Probability Weighted models in HPTN~037 for the time-varying package component, booster exposure, 
among all 560 intervention- and control participants over all 1,598 follow-up visits}
\centering
\footnotesize
\vspace{0.2in}
\begin{tabular}{lcccccccccc}
\hline
   {\bf Weights } &{Sum} &  { Mean} &  {SD} &  {Median} & 1$\%$ & 99$\%$  & Min & Max \\   
   \hline
 Unstabilized & 1,727.11&1.081 & 0.712 &1.000&1.000&1.363&1.000&13.47\\
  Stabilized & 1,590.98&0.996 & 0.047& 1.000  & 0.969 & 1.043& 0.425 &1.120\\
    \hline
\end{tabular}
\label{stabwweightstable}
\vspace{0.25in}
\raggedright
\hspace{1in}
SD: Standard deviation
\end{table}

\begin{table}[!htp]
\caption{Distribution of the weights employed in the inverse probability weighted models in HPTN~037 for the time-varying package component, booster exposure, 
among the 66 intervention networks with 168 participants at the 18-month visit}
\centering
\footnotesize
\vspace{0.2in}
\begin{tabular}{lcccccccccc}
\hline
   {\bf Weights } &{Sum} &  { Mean} &  {SD} &  {Median} & 1$\%$ & 99$\%$  & Min & Max \\   
   \hline
 Unstabilized &347.84 &1.060&0.690&1.000&1.000&1.360&1.000&13.47
\\
  Stabilized & 324.90& 0.991& 0.071& 1.000& 0.522& 1.050& 0.424& 1.120\\
    \hline
\end{tabular}
\vspace{0.25in}
\raggedright
\hspace{1in}
SD: standard deviation
\end{table}

\addcontentsline{toc}{chapter}{Bibliography}
\bibliographystyle{biom} \bibliography{ref}